\documentclass{aa}
\usepackage{newtxtext,newtxmath}

\usepackage[T1]{fontenc}

\usepackage{epsfig,graphicx,natbib}
\usepackage{longtable}
\usepackage{amssymb}
\usepackage{amsmath}
\usepackage{mathrsfs} 
\usepackage{color}
\usepackage{subcaption}
\usepackage{booktabs}
\usepackage{xspace}
\usepackage{float}
\usepackage{longtable}
\usepackage{breqn}
\usepackage{algpseudocode}
\usepackage{algorithm}
\usepackage{hyperref}

\usepackage[raggedright]{sidecap}

\def\muas{\mu{\rm as}}

\def\m87{M87*}

\def\doghit{\texttt{DoG-HIT}\xspace}
\def\moead{\texttt{MOEA/D}\xspace}

\usepackage{comment}

\providecommand{\nolinenumbers}{}

\begin{document}

\title{Constraining jet parameters in M87 with multi-frequency very long baseline interferometry images}

\author{Hendrik Müller
          \inst{1}\thanks{\email{hmuller@nrao.edu} \\ Both first authors have contributed equally to this work.}
          \and 
        Saurabh
        \inst{2}\thanks{\email{saurabh@mpifr-bonn.mpg.de} \\ Both first authors have contributed equally to this work.}
        \and 
        Maciek Wielgus
        \inst{3}
        \and
        Sebastiano von Fellenberg
        \inst{4,2}
        \and
        Andrei Lobanov
        \inst{2}}

\institute{
\inst{1}National Radio Astronomy Observatory, P.O. Box O, Socorro, NM 87801, USA\\
\inst{2}Max-Planck-Institut für Radioastronomie, Auf dem Hügel 69, D-53121 Bonn, Germany\\
\inst{3}Instituto de Astrofísica de Andalucía-CSIC, Glorieta de la Astronomía s/n, E-18008 Granada, Spain\\
\inst{4}Canadian Institute for Theoretical Astrophysics, University of Toronto, 60 St. George Street, Toronto, ON M5S 3H8, Canada
}

\date {Received  / Accepted}

\authorrunning{Müller+Saurabh}
\titlerunning{Semi-analytic modeling of EHT, GMVA, RadioAstron and VLBA images }

\abstract
 {The relationship between the central accreting region and the innermost jet within the inner few hundred microarcseconds in M87 remains a central open question in horizon-scale astrophysics. While the Event Horizon Telescope (EHT) resolves the black hole shadow at 230\,GHz, further cm-mm Very Long Baseline Interferometry (VLBI) observations with the Global Millimetre VLBI Array (GMVA), the Very Long Baseline Array (VLBA) and RadioAstron constrain the jet geometry on scales of $0.1 - 1~\rm{mas}$. A self-consistent framework connecting these regimes is required to constrain the physical conditions near the jet base.}
 {We investigate which accretion-jet configurations are simultaneously consistent with (i) transverse jet-width measurements at $22-86\,{\rm GHz}$, (ii) upper limits on unresolved jet emission on intermediate $230\,\rm{GHz}$ baselines, (iii) EHT shadow observables (diameter, flux, and asymmetry), and (iv) the jet-counterjet ratio of flux density reported at 22-86 GHz.}
 {We perform a seven-dimensional parameter sweep of a stationary axisymmetric semi-analytic accretion-jet model in Kerr spacetime, varying black hole spin, jet collimation index, opening angle, density normalization, electron temperature and gradient, and bulk Lorentz factor. We perform general relativistic ray-tracing with radiative transfer to obtain synthetic synchrotron images of M87* at $22,~43,~86,~230~ \rm{GHz}$. The images are compared against observational constraints from multiple VLBI campaigns at these frequencies from 2013 until 2021.}
 {Independent observables constrain distinct physical aspects of the model. The 22--86\,GHz jet-profile constraints strongly favor parabolic collimation and bracket the opening angle. The 230\,GHz and mm-flux limits exclude cold or overly dense jets that would overproduce emission on intermediate EHT baselines. The jet-counterjet ratio provides the strongest kinematic constraint, restricting the bulk motion near the jet base to mildly relativistic values. The intersection of all constraints reduces the explored parameter space to a compact region favoring parabolic collimation ($q\sim1.8$), opening angles $44^{\circ}$--$48^{\circ}$, hot ($T_{0,j}\sim1-2\times10^{12}~K$), low-density jet sheaths, and mildly relativistic bulk motion ($\Gamma_j\sim 1.5$). Extreme spin configurations are disfavored only when compact shadow observables are included and combined with the jet constraints.}
 {Within the explored model class, the combined constraints converge on a hot, parabolically collimated, mildly relativistic emitting jet sheath emerging from $\sim 5\,r_g$. This result suggests that current multi-frequency VLBI data already capture the dominant physical ingredients of the M87 jet base. Future short-baseline and multi-frequency observations will further test this sheath-dominated interpretation and refine constraints on jet launching and acceleration at horizon scales.}


\maketitle
\nolinenumbers

\section{Introduction}
M87 is a giant elliptical galaxy and one of the most studied active galactic nuclei (AGN). Its relativistic jet, observed across the electromagnetic spectrum \citep{M87_MWL,M87_MWL_B}, including optical \citep{Perlman2011}, X-ray \citep{Marshall2002}, infrared \citep{Roeder2025}, and gamma-ray \citep{Abramowski2012}, has a helical, triple-peaked structure at milliarcsecond scales at radio frequencies, likely due to precession or evolving jet instabilities \citep{Asada2016, Hada2017, Nikonov2023, Cui2023}, and exhibits a quasi-parabolic envelope down to a few gravitational radii, as shown by space, cm and mm-VLBI \citep{Asada2012, Hada2013, Nakamura2013, Nakamura2018, Kim2018, Kim2023, Lu2023, Kim2025}.

\begin{figure}
    \centering
    \includegraphics[width=\linewidth]{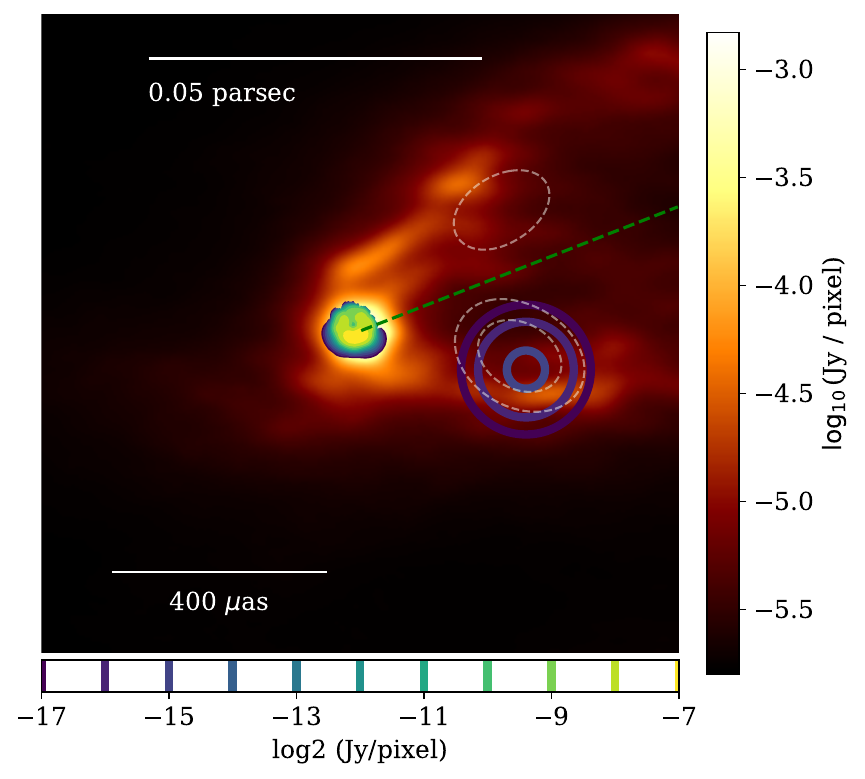}
    \caption{Fiducial ring structure of the \m87 black hole shadow (green contour) with a single Gaussian component (solid blue contours) and double Gaussian components (dashed contours) reported by \citet{saurabh2025}, overplotted on the jet in \m87 observed at $86\, \mathrm{GHz}$ (heatmap) with the GMVA \citep{Lu2023, Kim2025}. The green dotted line shows the jet orientation. The figure is reproduced from \citet{saurabh2025}, Fig. 11.}
    \label{fig:eht_gmva}
\end{figure}

At horizon scales, the Event Horizon Telescope (EHT) has imaged the event-horizon scale region of M87 at 230 GHz, resolving a compact bright ring-like emission structures with substantial central brightness depression interpreted as the black hole shadow \citep{M87p1, M87p2, M87p3, M87p4, M87p5, M87p6}. Subsequent studies extended these measurements to polarization \citep{M87p7,M87p8,M87p9} and demonstrated structural stability of the ring morphology across multiple observing epochs including 2017, 2018, and
2021 \citep{M87_2018p1, M87_2021}. Earlier proto-EHT analyses
and model-fitting studies have additionally constrained compact emission components using sparse but sensitive baseline measurements \citep{Wielgus2020}. Recently, \citet{Lu2023} presented the edge-brightened innermost part of the jet, imaged with the GMVA at 86 GHz. \citet{saurabh2025} provided evidence for diffuse emission in EHT images and showed the fiducial ring structure of the M87* black hole shadow overlaid on the 86 GHz jet observed with the GMVA \citep{Lu2023}, illustrating the alignment of the southern arm of the edge-brightened jet with the southwest emission reported by the EHT, see Fig. \ref{fig:eht_gmva}.

Understanding how the horizon–scale emission imaged by the EHT connects to the formation and early collimation of the relativistic jet remains a central open problem in black hole accretion physics. General relativistic magnetohydrodynamics (GRMHD) simulations demonstrate that magnetically dominated accretion flows can simultaneously produce a bright shadow and powerful jets \citep[see, e.g.,][]{Tchekhovskoy2011,Moscibrodzka2016, M87p5, M87_2021}, yet observationally establishing this connection requires linking measurements that probe fundamentally different spatial and physical regimes. While $\rm{cm}$–$\rm{mm}$ VLBI observations resolve the jet geometry and collimation profile on scales of $10^2$–$10^4\,r_g$ \citep{Hada2013,Nakamura2018,Lu2023,Kim2025}, where $r_g$ is the gravitational radius, the EHT constrains emission originating within $\sim10$–$20\,r_g$ of the black hole \citep{M87p1,M87p2,M87_2018p1,M87_2021}. Bridging these scales observationally therefore provides a direct avenue to test whether a single physical configuration can account for both the compact horizon-scale emission and the emerging jet structure. Several complementary diagnostics enable this connection: multi-frequency VLBI measurements at $22$–$86\,\rm{GHz}$ constrain the transverse jet width evolution and opening geometry of the flow \citep{Asada2012,Kim2018b,Lu2023}; intermediate and short EHT baselines place stringent limits on unresolved compact jet emission at $230\,\rm{GHz}$, probing plasma conditions within $\sim10$–$10^2\,\mu$as of the black hole \citep{Wielgus2020,M87_2021}; horizon-scale ring observables (including diameter, total flux density, and azimuthal brightness asymmetry) constrain emission shaped by relativistic lensing and Doppler boosting \citep{M87p1,M87_2018p1,M87_2021}; and the jet–counterjet flux ratio of total integrated intensity provides independent constraints on bulk flow speed, inclination and Doppler beaming near the jet base \citep{Hada2013,Kim2018,Kim2023}.

In this work, we investigate which accretion-jet configurations can simultaneously satisfy the diverse set of observational constraints described above within a single, self-consistent modeling framework. Individual datasets have previously been interpreted with phenomenological image-domain models or with global GRMHD simulations. GRMHD models of magnetically arrested disks around spinning black holes, combined with non-thermal electron distributions, reproduce the broadband spectrum and the collimation profile of M87 \citep{CruzOsorio2022, Fromm2022}, and a Blandford--Znajek jet launched from such a disk reproduces the width and limb brightening of the jet at millimeter wavelengths \citep{Yang2024}. A systematic exploration of the parameter space linking horizon-scale emission to milliarcsecond jet structure remains comparatively limited, because most GRMHD simulations only probe scales of a few tens of $r_g$, and only some dedicated large-scale simulations probe the dynamics of the extended jet. In particular, constraints derived independently from jet collimation measurements, EHT compact-structure observables, and Doppler beaming diagnostics often probe different physical degrees of freedom and may admit mutually incompatible solutions when considered in isolation. A unified treatment is therefore required to determine whether a physically plausible steady-state configuration can reproduce the ensemble of available measurements simultaneously.

To address this problem, we employ a stationary, axisymmetric semi-analytic disk-jet prescription in Kerr spacetime that captures the dominant geometric and emission properties of a radiatively inefficient accretion flow coupled to an emitting jet sheath. This approach enables thorough and controlled exploration of model parameter space while retaining the essential relativistic effects governing synchrotron emission and photon propagation near the black hole.
We perform a multi-dimensional parameter exploration varying the black hole spin, jet collimation index, outer opening angle, jet electron density normalization, electron temperature and its radial gradient, and the bulk Lorentz factor of the flow (see Table~\ref{table:parameters_overview}). These parameters directly influence the jet geometry, emissivity distribution, optical depth, and Doppler boosting, and are therefore constrained by different subsets of the observational data.
For each model realization, polarized synchrotron images are generated using general relativistic ray tracing with radiative transfer in Kerr spacetime using {\texttt ipole} \citep{Noble2007,Moscibrodzka2018}. Synthetic images are computed at $22,~43,~86,$ and $230~\rm{GHz}$ in order to directly match the frequency coverage of existing VLBI observations spanning cm-mm wavelengths. The resulting model images are compared against transverse jet width measurements, compact-flux limits derived from intermediate EHT baselines, horizon-scale ring observables, and jet-counterjet flux ratios compiled from multiple observational campaigns. By confronting each model with these independent constraints simultaneously, we aim to identify the subset of physically viable configurations capable of reproducing both the large-scale jet morphology and the compact emission near the black hole within a unified steady-state scenario.

The paper is organized as follows. In Sect.~\ref{sec:obsconstraints} we summarize the observational constraints used in this work and discuss their interpretation and limitations. Sect.~\ref{sec:model} describes the semi-analytic accretion--jet model, parameter space, and radiative transfer setup. Sect.~\ref{sec:results} presents the parameter filtering and resulting constraints obtained from combining all observables. In Sect.~\ref{sec:discussion} we discuss the physical implications and limitations of the model assumptions. Conclusions are presented in Sect.~\ref{sec:conclusion}.

\section{Observational constraints} \label{sec:obsconstraints}
In this section, we summarize the observational constraints on the innermost jet that we aim to fit with semi-analytic models. All of them were reported in earlier works. A combined analysis of M87* across multiple frequencies and instruments necessarily relies on observations obtained at widely separated epochs. Global VLBI campaigns such as GMVA, EHT, RadioAstron, and VLBA monitoring programs typically observe the source only once or a few times per year, and in several cases only single high-resolution epoch exists. Consequently, the available constraints sample different realizations of the turbulent accretion flow and jet over nearly a decade.

To enable a unified comparison, we adopt the working assumption that some characteristic properties of the innermost jet and the black hole shadow remain approximately stationary over multi–year timescales.  This is partly motivated by the extensive monitoring of the \m87 jet at larger scales \citep{Lister2018, Walker2018, Cui2023} which report a wobbling, potentially precessing jet with a period of $\sim 7$ years, but a relatively small amplitude of only $10$ degrees. The similarity of the images of the black hole shadow obtained with the EHT across three different years in total intensity indicate relatively stable features at the event horizon \citep{Wielgus2020, M87_2021}, for instance, the diameter of the ring is consistent across all three epochs.

We emphasize that the inner $50\,r_g$ (or $\sim200\,\mu$as) of the jet has not yet been monitored with comparable temporal cadence, and therefore may exhibit stronger variability than assumed here. Our analysis should therefore be interpreted as identifying steady-state configurations capable of reproducing the ensemble of observed constraints, rather than modeling any individual epoch.

In the following subsections, we discuss every observed quantity that that we aim to simultaneously fit with our semi-analytic model. We show summary tables of all observables and observed quantities of the jet adopted in this manuscript in Tab. \ref{table:parameters_overview} (fixed/observed parameters) and Tab. \ref{table:observables_overview} (observables to be fitted by the model).

\begin{table*}
\caption{Simulation model parameters for M87*}
\label{table:parameters_overview}
\centering
\begin{tabular}{lll}
\hline\hline
Parameter & Estimate & Parameter description \\
\hline
$M_{\rm BH}$ & $6.5 \times 10^{9}\,M_\odot$ & Black hole mass \\
$D_s$ & $16.9\,\mathrm{Mpc}$ & Distance to the source \\
$\phi_i$ & $163^\circ$ & Inclination angle\\
PA & $-69^\circ$ & Jet position angle (East of North) \\
\hline
$n_{e,0}$ & $10^{4}\,\mathrm{cm^{-3}}$ & Disk electron number density \\
$T_{e,0}$ & $10^{11}\,\mathrm{K}$ & Disk electron temperature \\
$\alpha$ & $1.5$  & $n_{e,\rm disk}$ density power-law index \\
$\beta$ & $0.84$  & $T_{e,\rm disk}$ temperature power-law index \\
$H$ & $0.5$  & Disk geometric thickness parameter \\
$z_b$ & $5\,r_g$  & Jet base height \\
\hline
$\mathbf{B}$ & Toroidal & Magnetic field geometry \\
FOV & $2000\,\mu\mathrm{as}$ & Field of view \\
$N_x \times N_y$ & $200 \times 200$ & Image resolution \\
\hline
$a$ & $\{-0.94,\,-0.5,\,0,\,0.5,\,0.94\}$ & $^*$Dimensionless black hole spin \\
$q$ & $\{1.0,\,1.2,\,1.4,\,1.6,\,1.8,\,2.0\}$ & $^*$Jet collimation (shape) index \\
$\theta_o$ & $ \{24^\circ, 28^\circ, 32^\circ, 36^\circ, 40^\circ, 44^\circ, 48^\circ, 64^\circ, 68^\circ, 70^\circ\}$ & $^*$Jet outer opening angle \\
$\theta_i$ & $\theta_o - 3.5^\circ$ & Jet inner opening angle (sheath thickness) \\
$n_{0,j}$ & $\{0.001,\,0.005,\,0.01,\,0.05,\,0.1\}\,\mathrm{cm^{-3}}$ & $^*$Jet electron number density normalization \\
$T_{0,j}$ & $\{0.1,\,0.5,\,1,\,5,\,10,\,20\} \times 10^{11}K$ & $^*$Jet electron temperature normalization \\
$\beta_j$ & $\{0.01,\,0.1,\,0.2,\,0.3\}$ & $^*$Jet temperature power-law index \\
$\Gamma_j$ & $\{1.01,\,1.05,\,1.1,\,1.2,\,1.5,\,2.0\}$ & $^*$Jet bulk Lorentz factor \\
$\nu_{\rm obs}$ & $\{22,\, 43,\, 86,\, 230\}$~GHz & Observing frequency \\
\hline\hline
\end{tabular}
\tablefoot{An asterisk ($^*$) marks the parameters varied in the survey.
All other parameters remain fixed.}
\end{table*}
\begin{table*}
    \caption{Observables for M87}
    {
    \begin{tabular}{ll}
    \hline\hline
    Observable & Estimate \\
    \hline
    Black hole shadow asymmetry & $[0.15,0.32]$\\
    Black hole ring flux & $[0.4,0.92]\,\mathrm{Jy}$\\
    mm-flux & $[0.97, 1.58]\,\mathrm{Jy}$\\
    Transverse width profile & \\
    & $z > 0.2\,\mathrm{mas}$: $w \propto z^{k}$ where $k \in [0.47, 0.6]$ \\
    & $w = 0.44\,\mathrm{mas} \pm 0.1\,\mathrm{mas}$ at $z \in [0.36\,\mathrm{mas},0.46\,\mathrm{mas}]$ at 22 GHz\\
    &$w \approx 0.41\,\mathrm{mas} \pm 0.05\,\mathrm{mas}$ at $z\in [0.2,0.4]\,\mathrm{mas}$ at 86 GHz\\
    Jet-counterjet ratio & $12.5 \pm 7.5$\\
    EHT extended emission & Section \ref{sec:extendedEHT} \\
    \hline
    \end{tabular}}
    \label{table:observables_overview}
    \tablefoot{The shadow asymmetry, ring flux, and millimeter flux are from
    \citet{M87_2021}. The transverse width power-law index is from
    \citet{Kim2018}, and the 22 and 86\,GHz widths are from \citet{Kim2023}
    and \citet{Lu2023,Kim2025}, respectively. The jet--counterjet ratio is
    based on \citet{Hada2013,Kim2018,Kim2023}.}
\end{table*}

\subsection{Black hole shadow}
The distance to M87* has been reported in \citet{M87p6} based on measurements of the stellar population towards M87* as standard candles \citep{Blakeslee2008, Bird2010, Cantiello2018}. The mass of M87* has been derived from the ring radius observed in EHT observations. Here we adopt the value derived from the ring radius of the black hole by the EHT. The EHT has observed a diameter of $42 \pm 3 \,\mu\mathrm{as}$ \citep{M87p1, M87p4}, which remains remarkably consistent across multiple years \citep{M87_2018p1, M87_2021}. This yields a mass of $(6.5 \pm 0.7) \times 10^9\,M_\odot$ \citep{M87p6}.

The observed ring morphology deviates from perfect circular symmetry and exhibits a pronounced brightness enhancement toward the southern portion of the image. The position angle of this asymmetry $\eta$ varies between epochs \citep{Wielgus2020,M87_2021}, as is expected from individual draws from the variability of the turbulent accretion flow \citep{M87p5, M87_2018p2}. The amount of asymmetry, measured through the skewness of a fitted crescent $A$, is more stable across multiple years of observation, see Tab. \ref{table:m87_results}. A static model, however, is insufficient to capture the evolution of the position angle and brightness asymmetry. Therefore, we do not score on these quantities. See, however, \citep{saurabh2026_1, 2026ApJ..1000..231B}, where the position angle and brightness asymmetry of the compact emission were explicitly included as model constraints.

The integrated flux density associated with the ring component has also remained broadly consistent across observing campaigns \citep{M87p4, M87_2018p1, M87_2021}. The total flux of the ring feature remains relatively stable, remaining within the range of $F_{\rm com} \in [0.4,0.92]\,\mathrm{Jy}$.  Here we apply the most conservative bounds derived from the lowest value and highest value derived across years. 

A similar approach is applied to the total millimeter flux $F_{\rm ALMA}$ measured by ALMA during the EHT campaign \citep{Goddi2021,M87p7}, which includes both compact and jet emission components. Using global bounds ensures that models are tested against the full range of currently observed variability.

At 86 GHz, \citet{Lu2023} reported a compact ring-like structure with a diameter larger than that of the 230 GHz ring. We do not include the 86 GHz structure as a quantitative model-selection constraint. Unlike the comparatively stable 230 GHz ring diameter \citep{M87_2021}, the physical origin of the enlarged 86 GHz structure has not yet been conclusively determined, and our stationary, axisymmetric prescription (see Sec. \ref{sec:model}) cannot self-consistently describe the processes that may control its size and morphology. Several, not necessarily mutually exclusive, effects may contribute, including synchrotron self-absorption, emission from the accretion flow and jet footpoints, and time-dependent changes in the magnetized accretion flow. Recent GRMHD calculations indicate that the 86 GHz ring can be considerably more variable than its 230 GHz counterpart, with diameters of approximately \(50\)–\(60\,\mu\mathrm{as}\) occurring commonly and larger structures of approximately \(60\)–\(70\,\mu\mathrm{as}\) appearing preferentially during strongly magnetically arrested states and magnetic-flux eruptions \citep{Saiz2026}. Applying its single-epoch observed diameter as a constraint could therefore associate a potentially transient feature with the stationary parameters of our model. We consequently exclude the compact 86 GHz structure from the quantitative analysis, while retaining the 86 GHz transverse jet-width measurements discussed in the following section.

\begin{table}
    \caption{Parameter constraints from 2017 to 2021}
    {
    \begin{tabular}{lccc}
    \hline\hline
    Parameter & 2017 & 2018 & 2021 \\
    \hline
    \rule{0pt}{2.5ex}
      $\hat{d}\;(\muas$)     &  $[42.0 , 46.4]$   & $[40.7 , 44.4]$  &  $[43.1 , 44.5]$   \\[1mm]
      $A$                     & $[0.15 , 0.22]$   & $[0.21 , 0.32]$    & $[0.22 , 0.25]$    \\[1mm]
      $\eta$ (deg)            & $[150 , 200]$     & $[209 , 222]$      &  $[200 , 208]$     \\[1mm]
      $F_{\rm com}$ (Jy)      & $[0.40 , 0.67]$   & $[0.40 , 0.72]$    & $[0.48 , 0.92]$     \\[1mm]
      $F_{\mathrm{ALMA}}$ (Jy) & $[1.19,1.47]$ & $[0.97,1.19]$ & $[1.21,1.58]$ \\
      \hline
    \end{tabular}}
    \label{table:m87_results}
    \tablefoot{The 68\% credible intervals are from Table~1 of
    \citet{M87_2021}. The $F_{\rm ALMA}$ ranges give the minimum and maximum
    values for each year from Table~2 of the same reference.}
\end{table}
 
\subsection{Jet profile}
The transverse jet profile in M87* within the inner one milliarcsecond has been observed at multiple frequencies. Here, we use results obtained from four frequencies, namely $23\,\mathrm{GHz}$, $43\,\mathrm{GHz}$, $86\,\mathrm{GHz}$ and $230\,\mathrm{GHz}$. Due to the challenges in detecting jet emission at $230\,\mathrm{GHz}$, we discuss constraints obtained from this frequency in an individual subsection and focus on the three lower frequencies here.

Decade-long monitoring at centimeter wavelengths constrains the jet position angle to $-69^\circ$ East of North \citep{Lister2018}, a value confirmed across higher-frequency observations probing progressively smaller spatial scales  \citep{Asada2012, Hada2013, Nakamura2013, Nakamura2018, Kim2023}. Although \citet{Cui2023} reported a quasi-periodic oscillation with a period of $\sim7$ years and amplitude of $\sim10^\circ$, this variation remains small compared to the intrinsic opening angle of the jet. We, therefore, adopt a constant position angle for the purposes of model comparison.

\citet{Lu2023} distinguished three different transverse jet profile regions: Fitting transverse jet widths obtained by \citet{Asada2012, Hada2013, Hada2016}, a parabolic jet has been reported at core-distance $z$ greater than 0.2 milliarcsecond. In fact, a transverse width of $w \propto z^{0.58 \pm 0.02}$ has been reported \citep{Mertens2016}. At distances closer to the core, the jet deviates from a parabolic profile, and naturally transforms into a quasi-cylindrical profile within the inner $100\,\mu\mathrm{as}$ from the black hole shadow \citep{Lu2023}. \citet{Kim2018} measured a power-law index $w \propto z^k, \,\,\,\,\, k = 0.5 \pm 0.03$ at 86 GHz, impacted by the area closer to the event horizon. However, the connection between the black hole shadow and the jet within the inner $200\,\mu\mathrm{as}$ remains observationally uncertain. We therefore restrict our analysis to the profile observed at core-distances greater than $0.2$ mas and adopt conservative bounds on the transverse width power-law index, requiring $k\in[0.47,0.60]$.

Additionally to the transverse jet profile, we are using the measured transverse jet widths at different frequencies and core separations to constrain our simulations. \citet{Kim2023} represents the highest resolution observations of the M87* jet at $23\,\mathrm{GHz}$ and has found a width $w \approx 0.44\,\mathrm{mas} \pm 0.1\,\mathrm{mas}$ for core separations of $z \in [0.32, 0.46]\,\mathrm{mas}$. At 86 GHz \citet{Kim2025} estimated $w \approx 0.41\,\mathrm{mas} \pm 0.05\,\mathrm{mas}$ at a core separation of $z \in [0.2,0.4]\,\mathrm{mas}$ at 86 GHz.

While the limb-brightened morphology of the M87 jet is well established across frequencies and spatial scales, the relative brightness of the northern and southern limbs is less robustly constrained, particularly in the innermost jet. The comprehensive analysis of transverse jet profiles at 8 and 15 GHz by \citet{Nikonov2023} did not find a persistent limb-brightness asymmetry. Within the inner milliarcsecond at 86 GHz, three independent imaging methods likewise did not recover a consistent brightness ordering between the two limbs, although the results show a slight preference for a brighter northern limb \citep{Kim2025}. By contrast, at 230 GHz the preferred diffuse emission is aligned with the southern rather than the northern limb \citep{saurabh2025}; see Fig. \ref{fig:eht_gmva} and the detailed discussion in the following subsection. Given this apparent dependence on frequency, spatial scale, and imaging method, we do not include the limb-brightness asymmetry as an observational constraint.

\subsection{Extended emission in the EHT observations} \label{sec:extendedEHT}
Despite the jet’s fading at high frequencies due to optically thin synchrotron emission \citep{M87_MWL}, it has been detected at EHT frequencies with ALMA \citep{Goddi2021}. 86 GHz VLBI with ALMA and GLT revealed a ring-like base and an edge-brightened jet \citep{Lu2023}, aligning with EHT's reported southwest emission enhancement \citep{Kim2025}. Detecting extended, non-ring emission with the EHT, however, has been limited by sparse short baseline coverage in the 2017–2021 data \citep{M87p4, M87_2018p1, M87_2021}. Still, several studies reported tentative features southwest of the ring: \citet{Broderick2022} modeled a $\sim$50\,$\mu$as component in 2017 data; similar results followed \citep{Arras2022, Carilli2022}, though potential beam sidelobe artifacts complicate interpretation \citep{Carilli2022}. Stronger evidence comes from 2021 intermediate-baseline closure triangles, where \citet{saurabh2025} found a feature $\sim$200\,$\mu$as  from the core aligning with the southern arm of the edge-brightened jet observed with the GMVA (see Fig. \ref{fig:eht_gmva}), and \citet{Georgiev2026} fitted a Gaussian offset westward using closure triangles that include a very short, intra-site baseline. Despite these efforts, a definitive imaging-based detection of extended emission remains elusive.

While the short and intermediate baseline uv-coverage of the EHT is not sufficient in any single epoch to robustly model the jet base, the array configuration has varied substantially over time, providing complementary constraints. Proto-EHT observations from 2013 included CARMA–SMT baselines of length $\sim 0.6\,G\lambda$ \citep{Wielgus2020}. The 2017 EHT observations added LMT–SMT baselines extending to $\sim 1.4\,G\lambda$ \citep{M87p1}, while in 2021 the inclusion of the KP–SMT and PV–NOEMA baselines provided sensitivity to emission close to the black hole shadow \citep{M87_2021}. Disentangling the contribution of jet emission from that of the compact core on these baselines is, however, intrinsically challenging. We therefore adopt a more conservative approach and ask a simpler question: what is the maximum flux density of jet emission that could remain unmapped by the black hole shadow images on these intermediate baselines? We emphasize that this approach assumes that the resulting upper limits are applicable across epochs, despite the known temporal evolution of the brightness morphology of the shadow.

For the 2021 data, and in particular for the KP–SMT and PV–NOEMA baselines, we rely on the extensive Monte-Carlo modeling of potential jet components presented by \citet{saurabh2025}, based on the fiducial image reconstructed with the \doghit\ algorithm \citep{Mueller2022, Mueller2023a}. That study demonstrated that any jet component resolved on the PV–NOEMA baseline must be fainter than $\sim 100\,\mathrm{mJy}$, which we adopt as a conservative upper limit for 2021 observations.

The 2017 EHT data do not permit an equivalent level of forward modeling due to their even sparser uv-coverage. To nevertheless derive meaningful upper limits, we proceed as follows. We flag all baselines shorter than $\sim2\,G\lambda$ and re-image the source using the \moead algorithm \citep{Mueller2023c}. \moead explores the full set of local minima in the imaging objective function, recovering not just a single maximum-a-posteriori solution but all image morphologies that can plausibly fit the data. Unlike many Bayesian approaches, it explicitly captures multimodal posterior landscapes in which multiple, equally valid solutions coexist. Detailed descriptions and applications of this framework to total intensity and polarization imaging can be found in \citet{Mueller2023c, Mueller2024b, Mus2024a, Mus2024b, Mus2025}.

From this procedure, we obtain an ensemble of shadow images that fit the longest EHT baselines. For each image mode, we compute the difference between the predicted and observed amplitudes on the SMT–LMT baseline. The maximum such discrepancy across all admissible modes is then adopted as an upper bound on the flux density that could be associated with unresolved inner jet emission. We note that several modes, including the \moead\ reconstruction reported in \citet{M87_2021}, already reproduce the SMT–LMT amplitudes without requiring any additional emission.

Finally, the extreme sparsity of the proto-EHT data from 2013 necessitates an even more conservative treatment. The uv-coverage precludes direct imaging, and \citet{Wielgus2020}, therefore, modeled the data using analytic ring models. We follow the same philosophy as above: among all models that reasonably fit the long-baseline data, we identify the maximum missing flux on the CARMA–SMT baseline and interpret this as an upper limit on unresolved jet emission. Instead of sampling image modes with \moead, we construct a grid of ring models spanning the reported 1-$\sigma$ uncertainties in ring diameter, width, asymmetry, and position angle from \citet{Wielgus2020}, and derive corresponding constraints from this ensemble.

\begin{figure}
    \centering
    \includegraphics[width=\linewidth]{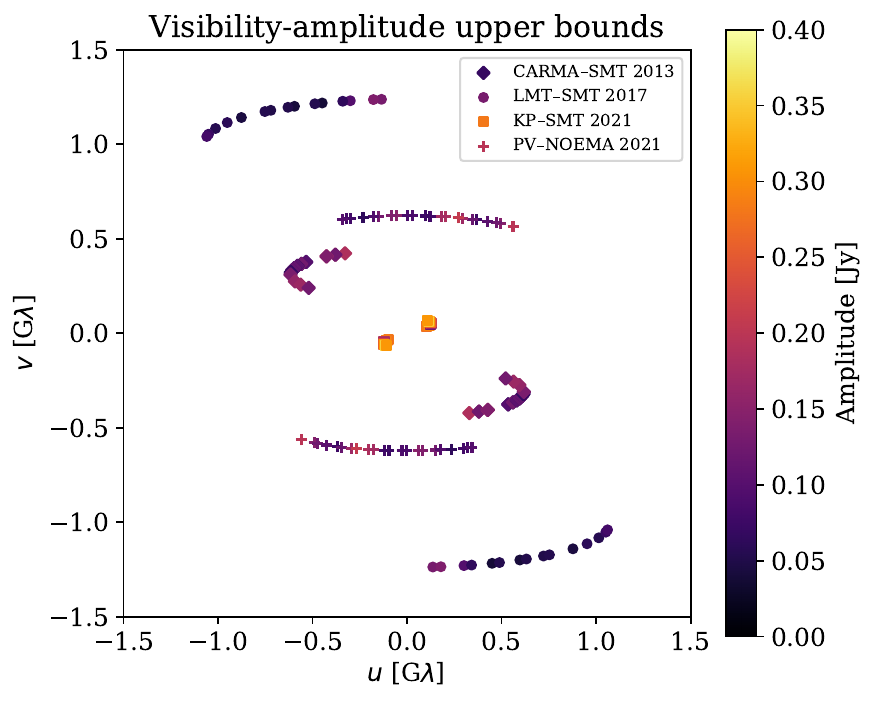}
    \caption{Upper bounds on jet emission per baseline across multiple years of EHT observations.}
    \label{fig:upper_bound_radplot}
\end{figure}

\begin{figure}
    \centering
    \includegraphics[width=\linewidth]{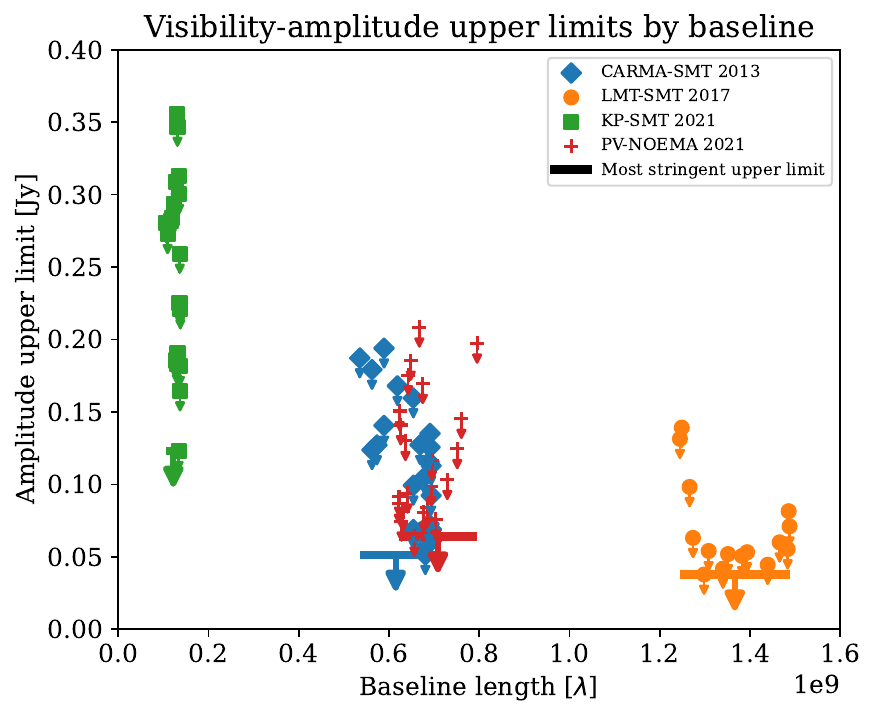}
    \caption{Visibility-amplitude upper limits as a function of projected baseline length, for every single visibility point. Each marker denotes an inferred upper limit, while the downward arrow indicates that the permitted amplitude lies below that value. The thick horizontal segment shows the most stringent upper limit for each baseline, defined as the lowest of its individual upper-limit estimates, and extends across the corresponding sampled baseline-length range. Thus, the lower position of a segment represents a tighter upper bound, not a lower limit.}
    \label{fig:upper_bound_uvdist_amp}
\end{figure}

Fig. \ref{fig:upper_bound_radplot} and Fig. \ref{fig:upper_bound_uvdist_amp} show composite plots of the derived upper limits on the jet emission across these epochs. We show the range of upper limits in Tab. \ref{table:obs_limits}. These derived limits are then used as filtering criteria for the semi-analytic models: for each synthetic realization we separate compact ring emission from jet emission and require that the predicted jet flux on the relevant spatial scales does not exceed the observational upper bounds.

\begin{table}
    \caption{Upper limits on jet emission by baseline}
    {
    \begin{tabular}{lcc}
    \hline\hline
    Observation & Baseline [$G\lambda$] & Upper Limit [Jy] \\
    \hline
    \rule{0pt}{2.5ex}
   CARMA-SMT 2013 & $0.54-0.69$ & $0.05-0.19$\\
   LMT-SMT 2017 & $1.24-1.49$ & $0.04-0.14$\\
   KP-SMT 2021 & $0.11-0.14$ & $0.12-0.36$\\
   PV-NOEMA 2021 & $0.62-0.8$ & $0.06-0.21$\\
      \hline
    \end{tabular}}
    \label{table:obs_limits}
    \tablefoot{For each observation, the table gives the range of sampled
    projected baseline lengths and the range of upper limits inferred
    from the corresponding visibilities.}
\end{table}

\subsection{Counterjet}
Measurements of the jet–counterjet flux ratio provide an independent constraint on Doppler boosting and therefore on the bulk velocity of the flow close to the jet base. Since this observable depends on relativistic beaming rather than absolute emissivity normalization, it provides a complementary constraint to geometric and flux-based diagnostics.

\citet{Kim2023} reported a jet-to-counter-jet ratio $R_{j,cj} = 10 \pm 3$ from 22 GHz data obtained with the RadioAstron experiment, and a ratio $R_{j,cj} \in [6,11]$ from combining 22 GHz observations with 43 GHz observations. \citet{Kim2018} reported the ratio as integrated emission between $200\,\mu\mathrm{as}$ and $450\,\mu\mathrm{as}$ from the core. \citet{Hada2013} estimated $R_{j,cj} \in [5,20]$ from observations at 43 GHz and 86 GHz. \citet{Kim2018b} reported an  upper limit of $R_{j,cj} \leq 20$. Given the spread of values reported from these experiments, we apply most conservative bounds here $R_{j,cj} \in [5,20]$ integrated over a region between $200\,\mu\mathrm{as}$ and $450\,\mu\mathrm{as}$ from the core, also consistent with images reported in \citet{Hada2016, Walker2018, Kim2018}.

\section{Model} \label{sec:model}

In order to interpret the observational constraints described in Sect.\ref{sec:obsconstraints} within a unified physical framework, we employ a semi-analytic prescription for a radiatively inefficient accretion flow coupled to an emitting relativistic jet in Kerr spacetime. The goal of this approach is not to reproduce the full dynamical complexity of the jet, but rather to enable controlled and thorough exploration of physically motivated parameter space while retaining the dominant relativistic effects governing synchrotron emission and photon propagation near the black hole.

The model assumes a stationary and axisymmetric configuration of the background spacetime and of plasma. These assumptions are motivated by the long-term stability of the large-scale jet morphology and the statistical persistence of horizon-scale ring properties across multiple EHT observing campaigns \citep{M87p5, M87_2018p1, M87_2021}. Within this framework, time variability is interpreted as stochastic fluctuations about an underlying quasi-steady configuration rather than a fundamental change in global structure.

\subsection{Accretion flow}
The accretion flow surrounding M87* is expected to operate in a radiatively inefficient regime characterized by low accretion rates and geometrically thick plasma structures \cite[see, e.g.,][]{2014ARA&A..52..529Y}. GRMHD simulations further indicate that such flows naturally support strong magnetic fields capable of launching relativistic outflows through magnetically dominated funnels. Motivated by these results \citep{Tchekhovskoy2011, Moscibrodzka2016, M87p9}, we adopt simplified RIAF prescription that captures the dominant thermodynamic and density stratification relevant for synchrotron emission near the black hole.

We adopt a stationary semi‐analytic radiatively inefficient accretion flow (RIAF) model \cite[see, e.g.,][]{2018ApJ...863..148P, saurabh2026_1}. The accretion flow is represented by a geometrically thick and optically thin disk. In Boyer–Lindquist coordinates \((t,r,\theta,\varphi)\), the electron number density and temperature are prescribed as  
\begin{align}
n_{e,\rm disk}(r,\theta) 
  &= n_{e,0}\,\Bigl(\frac{r}{r_g}\Bigr)^{\!-\alpha}
    \exp\!\Bigl[-\tfrac{1}{2}\bigl(H\tan\theta\bigr)^{-2}\Bigr]\,, 
    \label{eq:ne} \\[6pt]
T_{e,\rm disk}(r)
  &= T_{e,0}\,\Bigl(\frac{r}{r_g}\Bigr)^{\!-\beta}\,,
    \label{eq:Te}
\end{align}
where $r_g=GM/c^2$, and ($n_{e,0}$, $T_{e,0}$) are number density and temperature values. We use standard Boyer-Lindquist coordinate system ($t,\,r,\, \theta,\, \phi$) in Kerr spacetime, a rotating black hole (BH), parametrized with a dimensionless spin parameter $a$. The thickness parameter $H$ controls the vertical height \citep{2018ApJ...863..148P,2022A&A...667A.170V}. The power-law indices $\alpha$ and $\beta$ are fixed to fiducial values $\alpha=1.5$ and $\beta=0.84$, motivated by previous spectral modeling and VLBI constraints on RIAF models of M87* \citep[e.g.,][]{2011ApJ...735..110B,2018ApJ...863..148P,2024A&A...682A..97W}.

To obtain the four-velocity $u^\mu$ of the RIAF, we adopt the Keplerian velocity prescription of \citet{2018ApJ...863..148P}. The radial and azimuthal components are therefore given by the corresponding Keplerian orbital motion, with $u^\theta=0$ and $u^t$ determined by the normalization condition $g_{\mu\nu}u^\mu u^\nu=-1$.

We emphasize that the adopted prescription does not attempt to model turbulence or time-dependent magnetic reconnection processes present in GRMHD simulations. Instead, it provides a controlled background medium within which the jet emission can be consistently embedded.

\subsection{Jet model}
Stationary and axisymmetric, semi-analytic jet models have proven effective for interpreting black hole jet observations. For example, \citet{2009ApJ...697.1164B} introduced a simple force-free jet model to predict mm-VLBI images of M87*, showing how the jet's footprint, collimation rate, and black hole spin affect the image morphology. \citet{2020ApJ...896...30A} likewise developed a self-similar, magnetically dominated jet model (in the force-free limit) to compute polarized emission maps for different plasma compositions. More recently, \cite[][]{2024ApJ...969...22O}  provided a detailed analytic connection between axisymmetric MHD outflows and their force-free limits and \citet{Gelles2025} showed that characteristic swings in jet polarization can be traced to underlying magnetospheric  features such as the light cylinder and the acceleration region, highlighting how analytic prescriptions of the field and flow structure directly map into observable polarimetric signatures in synthetic images. Additionally, \citet{Zhang2026} developed a semi-analytic framework for stationary axisymmetric GRMHD jets that produces polarized images from the near-horizon region out to large distances, and found that the polarization pattern near the horizon is controlled by black hole spin, whereas at large radii it reflects the jet collimation profile.
 
Here we adopt a semi-analytic approach complementary to \citet{2019A&A...624A..52V}, in which the jet geometry is defined by two conical surfaces, which delimit a thin emitting sheath emerging from a fiducial base height $z_b$. Observations of the M87 jet over several decades consistently indicate a quasi-parabolic collimation profile extending from parsec scales toward the black hole \citep{Asada2012, Nakamura2018, Kim2018b, Lu2023}. Such profiles are naturally expected in magnetically confined jets interacting with an external pressure gradient \citep{2009ApJ...698.1570L, 2009MNRAS.394.1182K}. We therefore parameterize the jet boundary using a power-law collimation prescription designed to reproduce the observed large-scale envelope while allowing controlled variation of the inner geometry.  The boundary of the jet can then be described by a generalized parametric equation which can be written as
\begin{equation}
\label{eqn:jet_parametetric}
a_{i,o}\,z(\rho) = \rho^{q},
\end{equation}
where $a_i$ and $a_o$ set the normalization of the inner and outer jet
boundaries, respectively. Here, $\rho=r\sin\theta$ is the cylindrical radius, and $q$ controls the jet collimation, with $q=1$ corresponding to a conical and $q=2$ to a parabolic geometry. To express the normalization in terms of a geometrical opening angle, we define $\theta_{i,o}$ as the polar angle of the corresponding boundary at the jet base, $z_b$, measured vertically from the black hole center along the polar axis. Since $\rho_{i,o}(z_b)=z_b\tan\theta_{i,o}$, the normalization can then be written in terms of the opening angles as
\begin{equation}
a_{i,o}=z_b^{\,q-1}\tan^q\theta_{i,o}.
\end{equation}
We fix the thickness of the emitting sheath by setting
$\theta_i=\theta_o-3.5^\circ$. This implies a relation between jet width $w$ and distance from the core $z$: $w(z) \propto z^k = z^{1/q}$. Instead of defining the inner opening angle, we assume a jet thickness of $3.5^{\circ}$, such that $\theta_i=\theta_o - 3.5^{\circ}$.
Inside the jet (i.e. where $\rho_i<\rho<\rho_o$), the electron density and temperature can be written as
\begin{align}
n_{e,\rm jet}(r,\theta) =& n_{0,j} \left(\frac{\rho_{\rm j}(z_b)}{\rho_j(z)} \right)^{2}, \\
T_{e,\rm jet}(z) =& T_{0,j} \left( \frac{z_{\rm b}}{z} \right)^{\beta_j}.
\end{align}
The jet base is fixed at $z_b=5r_g$, corresponding approximately to the region where magnetically dominated funnel outflows emerge in GRMHD simulations \citep{Tchekhovskoy2011, 2012MNRAS.421.1517D}. This model is a generalization of the conical jet prescribed in \cite{2019A&A...624A..52V}.

To model the four-velocity of the ejected gas inside the jet, we start by defining the Lorentz factor $\Gamma_j$, which is assumed to be constant, hence, the acceleration zone is discarded in this model. The four-velocity of the fluid, inside the jet, can then be written as:
\begin{equation}
    u^\mu_j = \Gamma_j(u^\mu_{\rm Z} + v^\mu_j),
\end{equation}
where $u^\mu_{\rm Z}$ is static zero-angular momentum observer (ZAMO) four-velocity, and $v^\mu_j=(v^t=0,v^r, v^\theta,v^\phi=0)$ is the spatial jet velocity measured in the ZAMO frame, tangent to the surface $z(\rho)$. We assume a constant Lorentz factor $\Gamma_j$ and neglect any acceleration region. The jet plasma carries no toroidal velocity in the ZAMO frame, whereas magnetically launched jets rotate, and rotation of the M87 flow has been inferred from a systematic difference between the apparent speeds of the northern and southern limbs \citep{Mertens2016}. At the small viewing angle of M87, a toroidal velocity projects onto the line of sight with opposite signs on the two limbs, so that it changes their Doppler factors in opposite directions at first order. Its main observable signature is therefore a brightness asymmetry of the jet with respect to its axis. In quantities integrated across the jet, such as the jet--counterjet ratio, the first-order contributions of the two limbs cancel, and the transverse width is set by the sheath geometry, so that both change only at second order in the toroidal velocity. Rotation thus constitutes an additional degree of freedom that governs the limb asymmetry which is neglected for the current constraints.

\subsection{Synchrotron emission and synthetic images} 

To connect semi-analytic accretion and jet model with observable  quantities, we compute synthetic synchrotron images by solving the general relativistic radiative transfer (GRRT) equation along null geodesics in the curved spacetime. In strong gravitational fields, synchrotron emission and absorption are influenced by light bending, Doppler beaming, gravitational redshift, and Faraday effects; correctly capturing these requires integrating the unpolarized radiative transfer equation along geodesics that are traced backward from a distant camera through the emitting plasma to the black hole vicinity. This approach is referred to as `backward raytracing' technique. We use the \texttt{ipole} code \citep[][]{Moscibrodzka2018}, which implements this technique numerically, simultaneously solving the general relativistic radiative transfer equation.

We adopt a relativistic $\kappa$ electron distribution function (eDF) to describe the emitting plasma in both the accretion flow and the jet sheath. This provides a physically motivated description of collisionless plasma heating in magnetically dominated environments near black holes. Particle-in-cell simulations of relativistic magnetic reconnection and turbulence show that such environments naturally produce non-thermal particle populations \citep[see, e.g.,][]{2014ApJ...783L..21S,2014PhRvL.113o5005G}. The $\kappa$ distribution contains a thermal-like core and a non-thermal high-energy tail, thereby capturing deviations from a purely Maxwell--Jüttner population without introducing an additional broken power-law prescription. Throughout this work, we fix $\kappa=3.5$. At high electron Lorentz factors, the $\kappa$-distribution approaches a power law with index $p=\kappa-1$, giving an optically thin spectral index $\alpha=(2-\kappa)/2=-0.75$ ($S_\nu\propto\nu^\alpha$) \citep{2016ApJ...822...34P,Davelaar2018}. This agrees with the spectral index of approximately $-0.7$ measured in the inner M87 jet at 22--43\,GHz \citep{Ro2023} and follows the common practice of constraining $\kappa$ using the observed optically thin spectrum \citep{Davelaar2018,Keuper2026}. Moreover, $\kappa=3.5$ is among the values adopted in horizon-scale modeling by the EHT \citep{SgrA.p5}. GRMHD models in which $\kappa$ is determined locally from particle-in-cell-based prescriptions yield $3\lesssim\kappa\lesssim7$ in the M87 jet sheath, with smaller values occurring in magnetically arrested flows \citep{Fromm2022}. A spatially uniform $\kappa=3.5$ therefore represents a physically plausible effective value at the hard-spectrum end of this range, although it does not capture spatial variations in the particle-acceleration conditions. The sensitivity of the multi-frequency morphology to this assumption is illustrated in Fig.~\ref{fig:kappa_comparison} of Appendix~\ref{app:inclination_kappa}, where we compare otherwise identical models with $\kappa=3.2$, $3.5$, and $5.0$. The synchrotron emission and absorption coefficients are computed using the fitting formulae of \citet{2016ApJ...822...34P}.

The magnetic field is prescribed to be purely toroidal throughout both the accretion flow and jet \citep[see, e.g.,][]{2009ApJ...697.1164B} with the normalization prescription following \cite{saurabh2026_1}. This is a simplification of the helical fields expected in magnetically launched jets. In total intensity the field enters the emissivity only through its strength and its pitch angle, so a moderate poloidal component mainly redistributes brightness between the two limbs and may have a smaller effect on the integrated quantities used here.
Proper-motion measurements and brightness temperature evolution indicate gradual acceleration of the M87 jet from sub-relativistic speeds near the core to relativistic velocities on larger scales \citep{Mertens2016, Kim2018, Walker2018,Roeder2025Tb}. Since the present study focuses on the innermost emission region, we adopt a constant bulk Lorentz factor as an effective parameter describing the average Doppler boosting within the model domain. This approximation allows direct comparison with jet–counterjet brightness ratios while avoiding additional degeneracies introduced by acceleration prescriptions.

We implement the corresponding model in \texttt{ipole}  and then generate synthetic synchrotron images for four different observing frequencies $\nu_{\rm obs} \in$ [$22,\, 43,\, 86,\, 230$]~GHz.

\subsection{Model parameters} \label{sec:model_parameters}
Our semi-analytic model contains several free parameters, listed in Table~\ref{table:parameters_overview}, that govern the jet physics and accretion flow dynamics, as well as black hole properties that are constrained by observations. We organize the parameter space into three categories: fixed/observed parameters determined by external constraints, free parameters spanning our exploration grid, and observables against which we score model viability.

\subsubsection{Fixed and observed parameters}
The fundamental black hole properties are fixed by independent observational constraints. The black hole mass ($M_{\rm BH}$) and distance ($D_{s}$) of M87* is set to $M_{\rm BH} = 6.4\times10^9 \rm{M}_\odot$ and $D_{s} = 16.9\,\rm{Mpc}$ respectively \citep{2011ApJ...729..119G, M87p6}. 
 The inclination angle relative to the jet axis, $\phi_i=163^{\circ}$, has been constrained through VLBI observations \citep{Mertens2016,Walker2018}. \citet{Mertens2016} reports an uncertainty of roughly $\pm 3^\circ$, confirmed independently by \citet{Walker2018}. The position angle on the sky is likewise fixed to match the observed jet orientation \citep[][]{Walker2018}.
 We ray trace images in the field-of-view (FOV) $=2000~\mu{\rm as}$, corresponding to $\approx500~\theta_g$, where $\theta_g \equiv {r_g/D_s}$ is the angular gravitational radius. For the accretion flow, we adopt fiducial normalizations for the electron number density and temperature to be $n_{e,0}=10^{4}\,\mathrm{cm^{-3}}$ and $T_{e,0}=10^{11}\,\mathrm{K}$, respectively. The power-law indices governing the radial scaling of density and temperature are fixed to $\alpha=1.5$ and $\beta=0.84$, respectively, consistent with spectral and VLBI brightness-temperature constraints \citep[e.g.,][]{2011ApJ...735..110B, 2024A&A...682A..97W}.

\subsubsection{Free parameters}
The model exploration encompasses seven primary dimensions in parameter space:
\begin{enumerate}
    \item Black hole spin: $a \in [-0.94,\, -0.5,\, 0,\, 0.5,\, 0.94]$ to assess the role of spin via frame-dragging on the jet morphology.
    \item Collimation parameter: $q \in [1,\, 1.2,\, 1.4,\, 1.6,\, 1.8,\, 2]$, which controls the jet opening profile through the generalized parametric shape index in Eq. \ref{eqn:jet_parametetric}. Lower values approach conical geometry ($q=1$), while higher values approach parabolic geometry.
    \item Opening angle: $24^{\circ} < \theta_o < 70^{\circ}$, defining the outer jet boundary and setting the jet half-opening. The inner boundary is determined by the jet thickness: $\theta_i = \theta_o - 3.5^{\circ}$.
    \item Jet electron density: $n_{0,j} \in [0.001,\, 0.005,\, 0.01,\, 0.05,\, 0.1]$ $\rm{cm}^{-3}$, controlling the baseline density of the emitting jet plasma and thus the synchrotron emission brightness.
    \item Jet electron temperature: $T_{0,j} \in [0.1,\, 0.5,\, 1,\, 5,\, 10,\, 20] \times 10^{11}\,\mathrm{K}$ setting the baseline electron temperature in the jet and critically determining the synchrotron spectrum and brightness temperature.
    \item Jet temperature power law index: $\beta_j \in [0.01,\, 0.1,\, 0.2,\, 0.3]$, the radial power-law index for the temperature profile, controlling how rapidly temperatures decline with height along the jet.
    \item Bulk Lorentz factor: $\Gamma_j \in [1.01,\, 1.05,\, 1.1,\, 1.2,\, 1.5,\, 2]$, governing the bulk motion of the relativistic jet plasma and directly affecting flux estimates and Doppler boosting in observations.
\end{enumerate}

\begin{figure}
    \centering
    \includegraphics[width=\columnwidth]{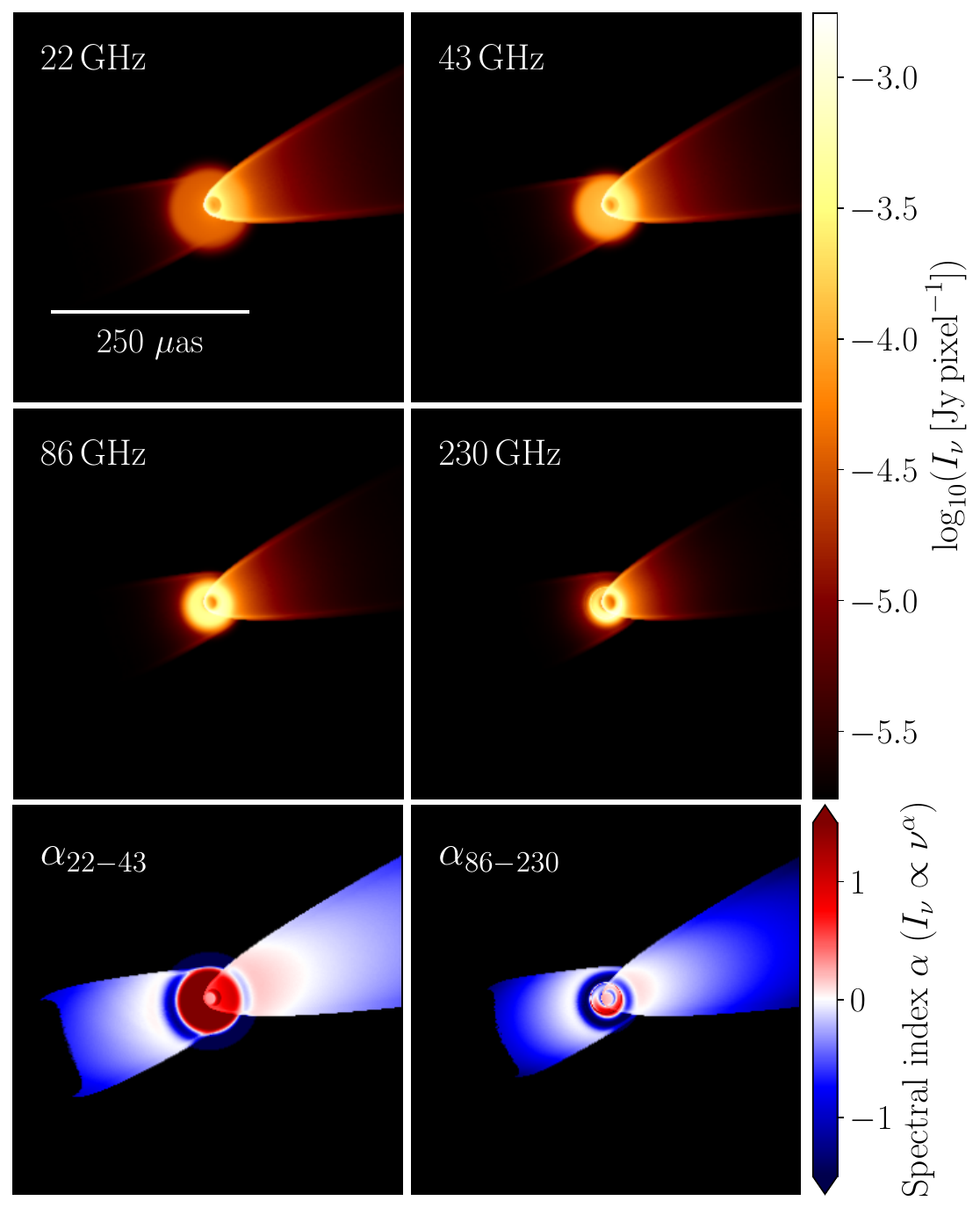}
    \caption{Synthetic synchrotron images of the fiducial accretion–jet model at four observing frequencies (22, 43, 86, and 230 GHz). In the bottom panels, we also show the spectral index maps.}
    \label{fig:raytrace_freq}
\end{figure}

\begin{figure*}
    \centering
    \includegraphics[width=0.7\linewidth]{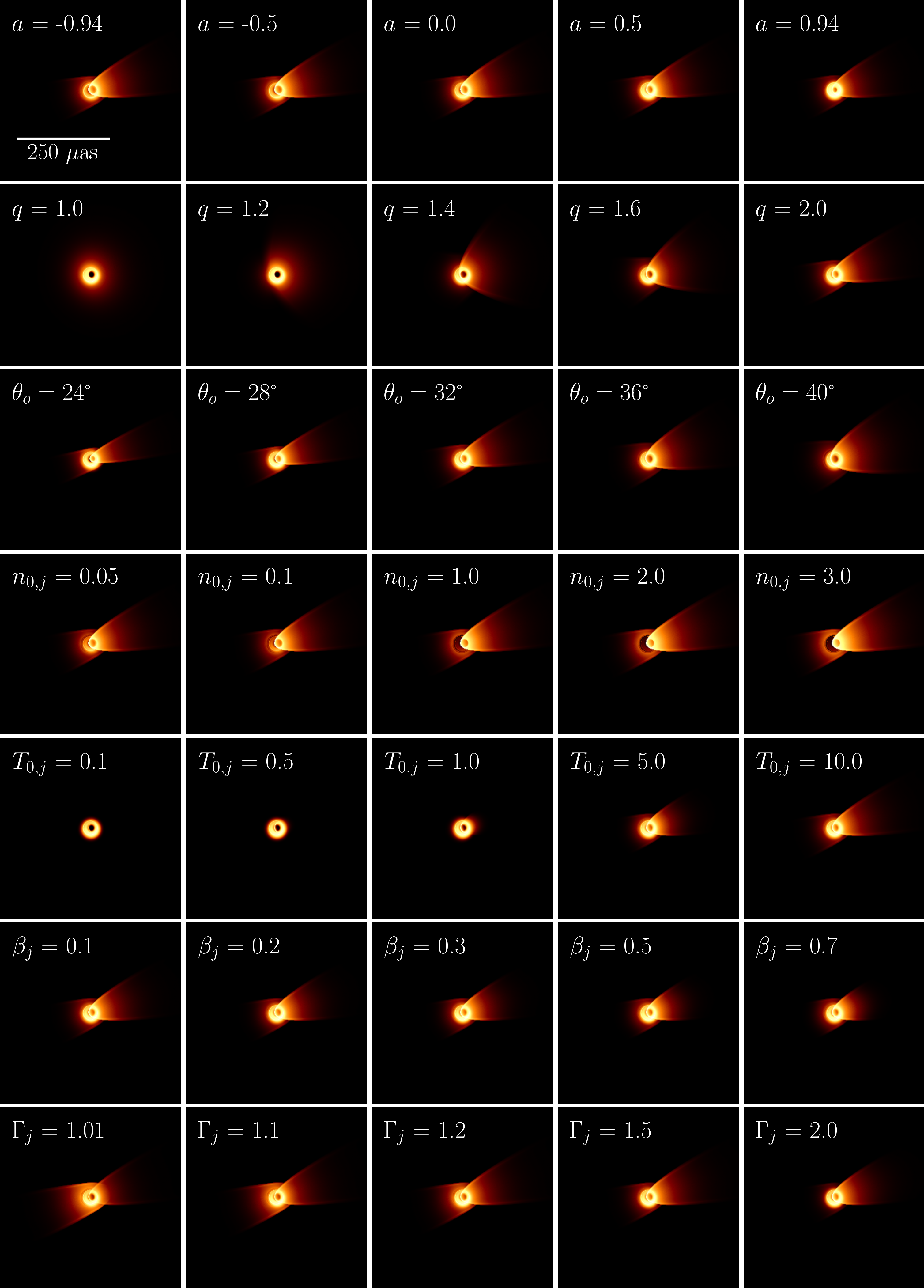}
    \caption{Ray traced synchrotron image at $230$~GHz illustrating the sensitivity of accretion-jet morphology to individual model parameters. Each row varies a single parameter ($a$, $q$, $\theta_o$, $n_{0,j}$, $T_{0,j}$, $\beta_j$, $\Gamma_j$), while all others are fixed. Columns show increasing values of the varied parameter.}
    \label{fig:raytrace_param}
\end{figure*}

\section{Results}\label{sec:results}
We begin by illustrating the qualitative dependence of the accretion–jet morphology on the explored model parameters. Figure~\ref{fig:raytrace_freq} presents synthetic synchrotron images of a fiducial configuration across observing frequencies from 22 to 230\,GHz, highlighting how different frequencies probe progressively smaller spatial scales toward the jet base and the compact region. Effects introduced by varying the parameters of the model can be seen in Fig.~\ref{fig:raytrace_param}.

Each model realization is evaluated against the observational constraints summarized in Sect.~2. Rather than fitting individual observables independently, we progressively filter the parameter space by requiring consistency with all constraints simultaneously. This approach enables us to identify which physical parameters are primarily constrained by each observable and to quantify the surviving region of viable configurations.

\subsection{Global parameter trends}\label{sec:global_parameter_trends}

\begin{figure}
    \includegraphics[width=\columnwidth]{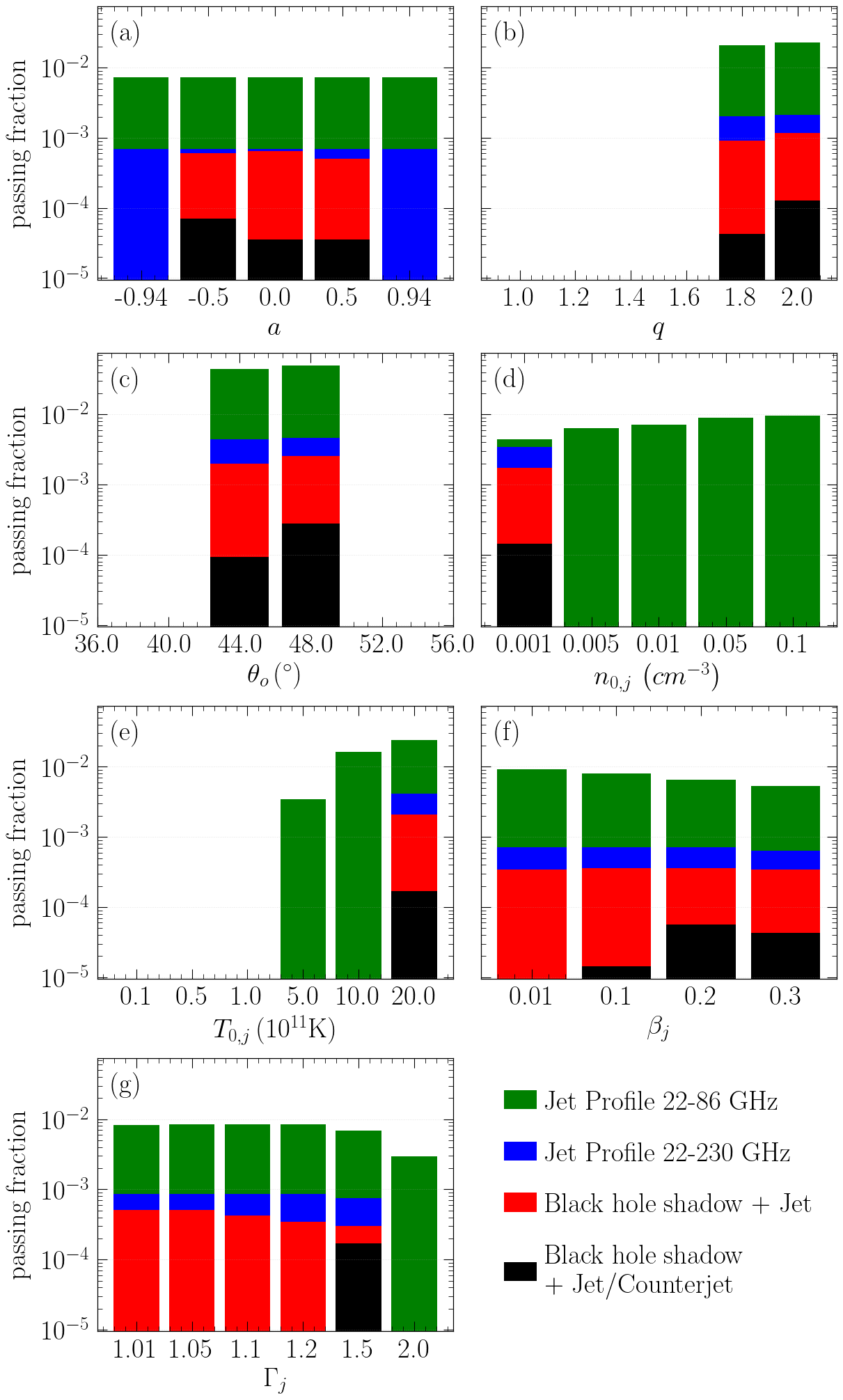}
    \caption{Fraction of total passing models for every model parameter. We show the fraction of passing parameters for constraints on the jet profile ranging from $22-86$ GHz (green), including additionally 230 GHz jet constraints (blue), and additionally constraints for the black hole shadow (red) and additionally the jet-to-counter jet ratio (black).}
    \label{fig:histograms}
\end{figure}

\begin{figure}
    \centering
    \includegraphics[width=\linewidth]{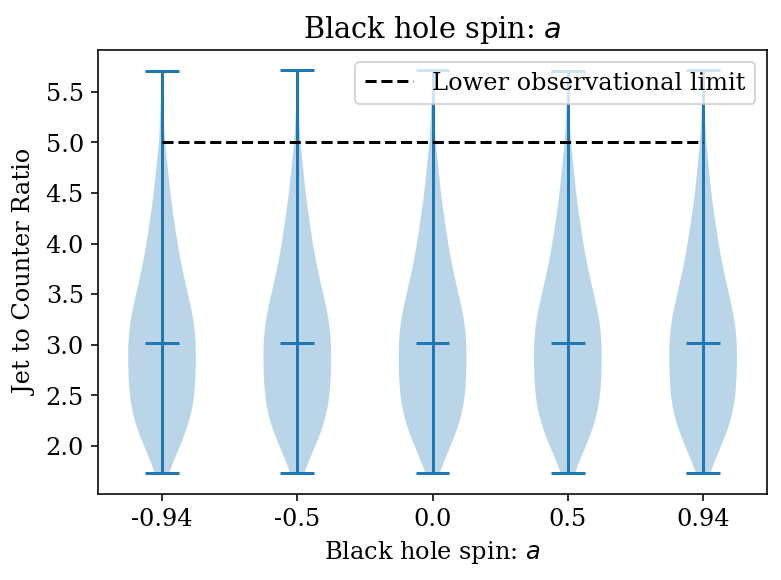}
    \caption{Measured jet-counterjet ratio as a function of black hole spin across all models passing 22-86 GHz jet profile constraints.}
    \label{fig:a_ratio}
\end{figure}

\begin{figure}
    \centering
    \includegraphics[width=\linewidth]{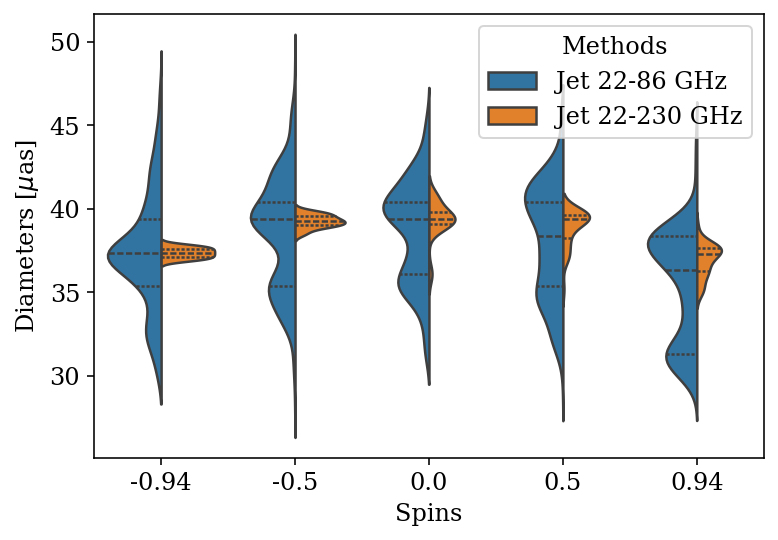}
    \caption{Measured diameters as a function of spin across all models that pass the 22-86 GHz jet profile constraints (blue), and additionally the 230 GHz jet profile constraints (orange).}
    \label{fig:spins_diameters}
\end{figure}

\begin{figure}
    \centering
    \includegraphics[width=\linewidth]{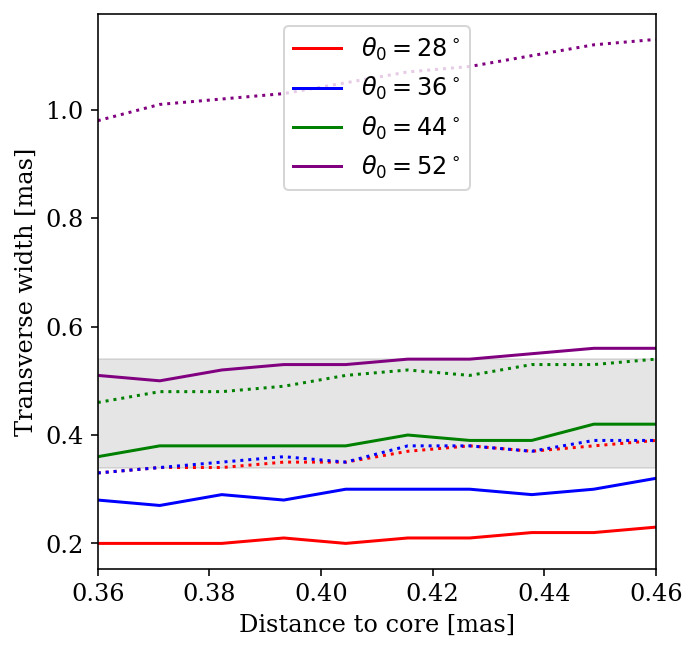}
    \caption{Minimum and maximum transverse widths as a function of distance to core at 22 GHz for different opening angles. Included are all models which pass all jet constraints from 22-230 GHz (including the jet-counterjet ratio) except for the transverse widths constraints.}
    \label{fig:transverse_widths}
\end{figure}

Figure \ref{fig:histograms} summarizes the fraction of models passing the observational constraints as a function of each individual model parameter. The passing fraction is shown for progressively stronger constraint sets, beginning with the jet-profile constraints at 22--86\,GHz (green), followed by the inclusion of 230\,GHz jet constraints (blue), black hole shadow observables (red), and finally the combined set including the jet-counterjet ratio (black). While Fig. \ref{fig:histograms} provides a statistical overview of the viable parameter space, Figs. \ref{fig:a_ratio}-Fig. \ref{fig:transverse_widths} illustrate the physical reasons why specific regions of parameter space are favored or excluded. Several parameters exhibit clear monotonic trends.

\paragraph{Black-hole spin $a$:}
The passing fraction shows only a weak dependence on spin when considering jet-related constraints alone. This is expected, since the jet morphology on scales of $\gtrsim 100\,\mu$as is primarily determined by the emission geometry and plasma properties rather than by relativistic lensing effects. 

Once shadow constraints are included, however, a mild preference for smaller or moderately negative spins emerges among otherwise viable jet solutions. This behavior is broadly consistent with the results of \cite{saurabh2026_1, 2026ApJ..1000..231B}, which found that the brightness asymmetry generally increases with $|a|$ and that models with small negative spins tend to produce overly symmetric images. The origin of this behavior is illustrated in Figs. \ref{fig:a_ratio} and Fig. \ref{fig:spins_diameters}. Figure \ref{fig:a_ratio} shows that the jet-counterjet ratio remains largely insensitive to spin. Although many models produce counterjets brighter than observed, viable solutions satisfying the jet-counterjet ratio constraint exist for all explored spins and the corresponding distributions do not exhibit a strong systematic dependence on $a$.

Fig. \ref{fig:spins_diameters} demonstrates that high spin configurations among all the models that otherwise reproduce the jet morphology tend to produce slightly smaller ring diameters. While acceptable solutions exist for all spins when considering only the diameter and 22--86\,GHz jet-profile constraints (blue distribution), the inclusion of 230\,GHz jet constraints (orange distribution) significantly narrows the allowed region. Most models that simultaneously satisfy the jet constraints produce ring diameters slightly smaller than observed, effectively disfavoring extreme spin configurations ($a=-0.94$ and $a=0.94$).

\paragraph{Collimation index $q$:}
Passing fractions increase markedly with $q$, with the highest values reached for $q \approx 2$. This preference for parabolic collimation is consistent with the observed transverse width relation $w \propto z^{0.58}$ \citep{Hada2016, Kim2018, Lu2023}, indicating that geometries approaching conical expansion fail to reproduce the observed jet envelope.

\paragraph{Opening angle $\theta_o$:}
Acceptable models cluster at large opening angles, $\theta_o \sim 44-48^\circ$. This behavior is explored in Fig.~\ref{fig:transverse_widths}, where the minimum and maximum transverse widths derived from models passing the 22--230\,GHz jet constraints (excluding the transverse-width scoring itself) are shown as a function of distance from the core. Smaller opening angles produce jets that remain too narrow at $\sim0.2$\,mas scales and therefore fail the transverse-width constraints, whereas excessively large opening angles lead to jets that become too wide at comparable separations.

\begin{figure}
    \centering
    \includegraphics[width=\linewidth]{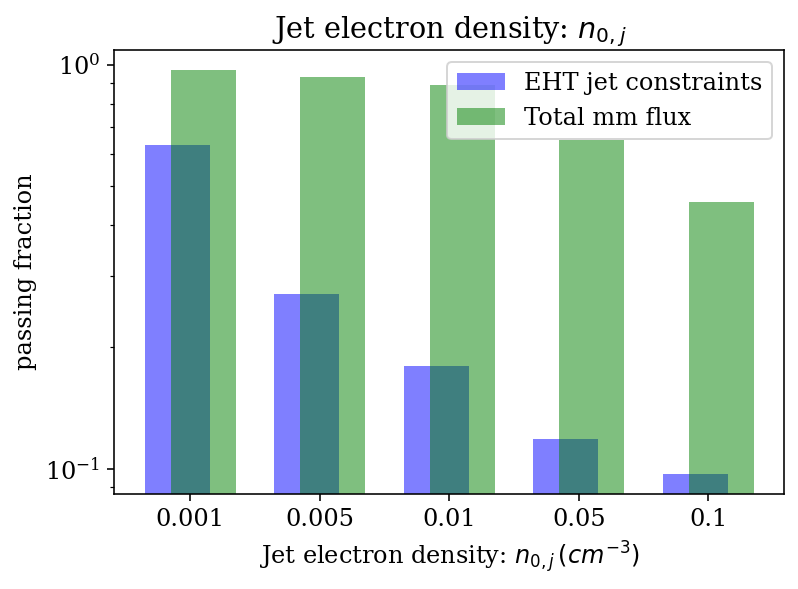}
    \caption{Fraction of passing models for different densities. We show the number of models passing the $230\,\mathrm{GHz}$ total flux measured with ALMA (green), and the number of models passing EHT jet constraints.}
    \label{fig:density}
\end{figure}

\paragraph{Electron density $n_{0,j}$:}
The jet-profile constraints at $22-86\,\mathrm{GHz}$ alone show only weak sensitivity to the density normalization, indicating that the large-scale morphology is largely geometry-driven. However, once the mm-flux and 230\,GHz constraints are included, higher densities become increasingly disfavored. Figure \ref{fig:density} presents a more detailed view on the scoring of the electron density. While the jet profile constraints are relatively insensitive against the electron density $n_{0,j}$, Fig. \ref{fig:density} shows that dense jets tend to exceed both the total mm flux measured with ALMA and the upper limits on unresolved jet emission derived from EHT baselines. This behavior arises because increasing density enhances synchrotron emissivity throughout the jet, leading to excessive emission on intermediate EHT baselines sensitive to the inner jet region. We note that there is not a singular baseline which is violated, but the models violate CARMA-SMT measurements in 2013 \citep{Wielgus2020}, measurements on LMT-SMT in 2017 \citep{M87p1}, and KP-SMT and PV-NOEMA measurements in 2021 \citep{M87_2021, saurabh2025}.

\paragraph{Electron temperature $T_{0,j}$:}
Electron temperature is one of the dominant parameters controlling model viability. Higher temperatures strongly increase the number of passing models. Temperatures $T_{0,j} \lesssim 1.0 \times 10^{11}\,\mathrm{K}$ fail to produce sufficiently long and bright jets for a measurable jet profile and transverse jet widths to match observed values at 22, 43, and 86 GHz. Higher temperatures increase the amount of optically thin emission and allow models to satisfy both the transverse jet profile and the extended emission constraints at 230 GHz, resulting in a higher passing fraction.

\begin{figure}
    \centering
    \includegraphics[width=\linewidth]{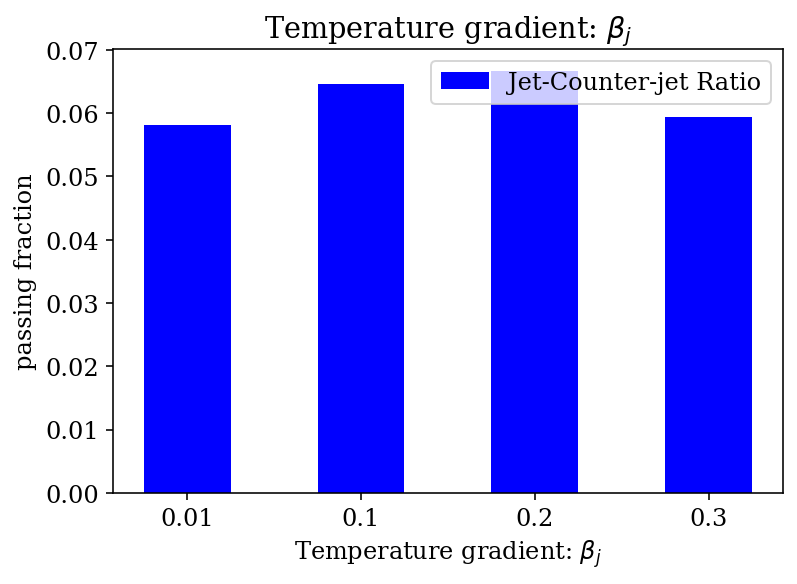}
    \caption{Fraction of models passing the jet-counterjet ratio as a function of $\beta_j$.}
    \label{fig:pow_T_ratio}
\end{figure}

\begin{figure}
    \centering
    \includegraphics[width=\linewidth]{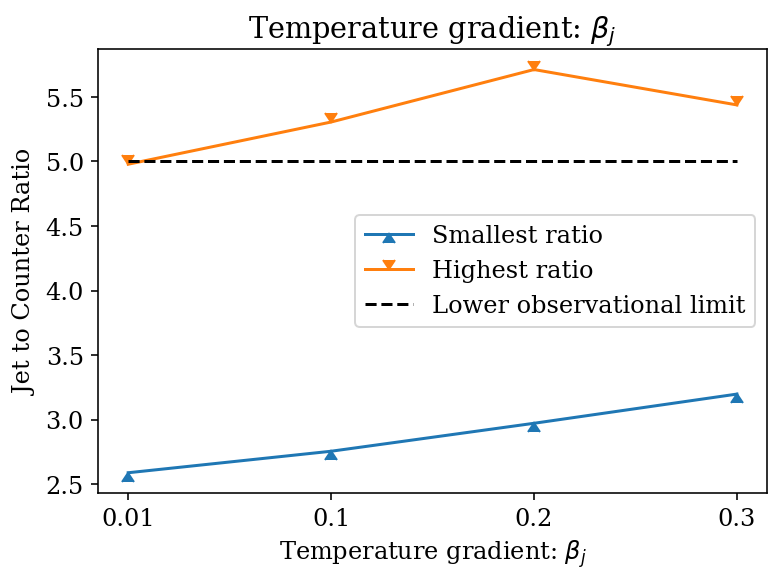}
    \caption{The lowest and the largest jet-counterjet ratio for every value of $\beta_j$ among all models that passed the jet profile constraints from 22-86 GHz.}
    \label{fig:pow_T_ratio_fill}
\end{figure}

\paragraph{Temperature gradient $\beta_j$:}
The dependence on the temperature gradient is comparatively weak for jet-profile and mm-flux constraints, producing a broad plateau of acceptable solutions. However, Figs. \ref{fig:pow_T_ratio} and \ref{fig:pow_T_ratio_fill} show that $\beta_j$ affects the jet-counterjet ratio through its influence on the relative contribution of outer jet emission. Models with gradients ($\beta_j \approx 0.2$) perform best with respect to the jet-to-counter jet ratio. We show in Fig. \ref{fig:pow_T_ratio} the fraction of passing models for $\beta_j$ among all simulated models. We do not note a particular trend. However, most of the models which pass the jet profile constraints overestimate the counter-jet, as is shown in Fig. \ref{fig:pow_T_ratio_fill}. This hints towards internal degeneracies between the temperature gradient and parameters controlling the jet profile more directly, e.g., the opening angle, that we will study in more detail in the next subsection.

\begin{figure}
    \centering
    \includegraphics[width=\linewidth]{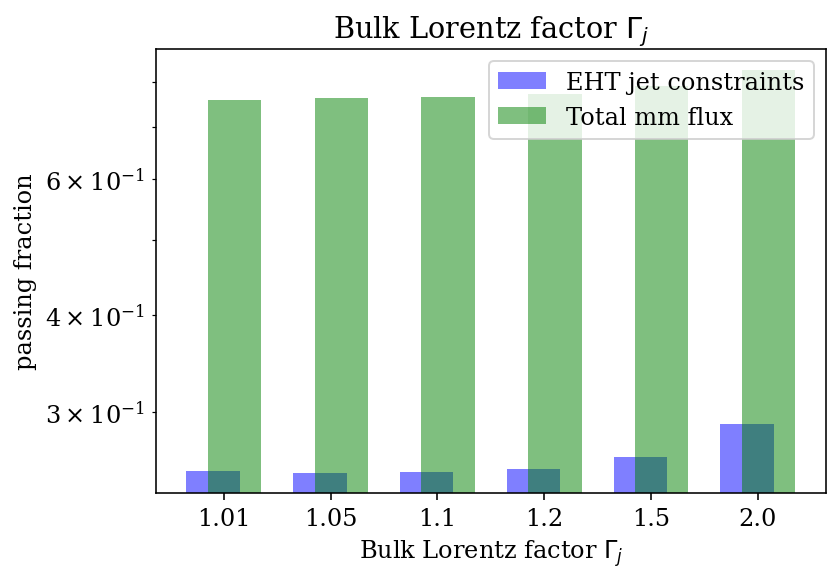}
    \caption{Fraction of passing models as a function of bulk Lorentz factor for the EHT jet constraints (blue) and the total mm-flux constraints (green).}
    \label{fig:gamma_230GHz}
\end{figure}

\paragraph{Bulk Lorentz factor $\Gamma_j$:}
The jet profile constraints at 22-86\,GHz only weakly constrain the Lorentz factor $\Gamma_j$. When we include 230\,GHz jet constraints, high Lorentz factors $\Gamma_j \sim 2.0$ get disfavored. We show in Fig. \ref{fig:gamma_230GHz} the fraction of passing models among all simulated models for the total mm-flux and 230 GHz jet emission. We note that $\Gamma_j \sim 2.0$ is not disfavored by the 230 GHz constraints alone, but only in combination with the jet profile constraints at 22-86\,GHz, hinting at correlations and degeneracies with other parameters that we will explore in more detail in the following subsection.

\begin{figure}
    \centering
    \includegraphics[width=\linewidth]{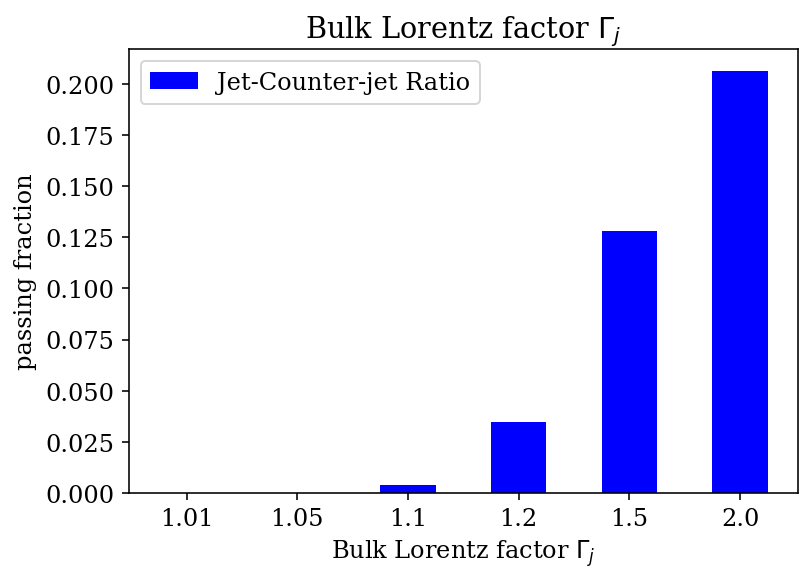}
    \caption{Fraction of passing models as a function of the bulk Lorentz factor for the jet-counterjet ratio.}
    \label{fig:gamma_ratio}
\end{figure}

\begin{figure}
    \centering
    \includegraphics[width=\linewidth]{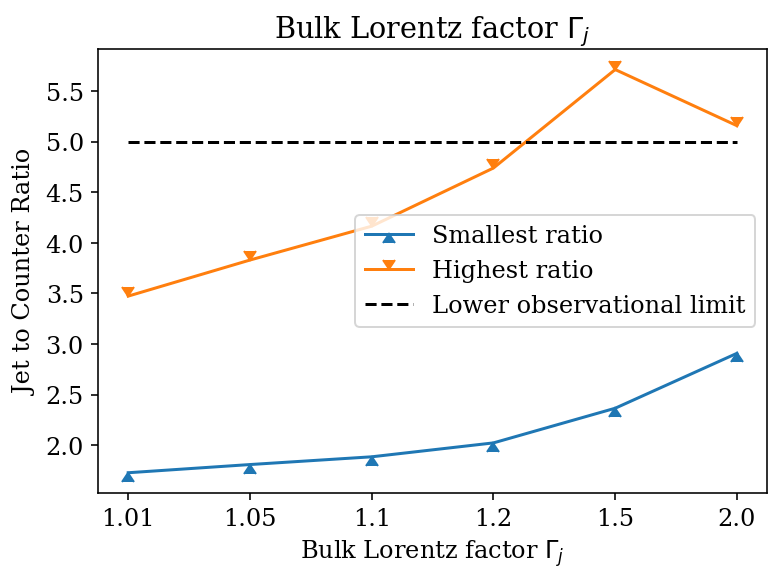}
    \caption{The lowest jet-counterjet ratio and the largest jet to counter-jet ratio for every different bulk Lorentz factor among all models that passed the 22-86 GHz jet profile constraints.}
    \label{fig:gamma_ratio_fill}
\end{figure}

Among all the models which pass the jet profile constraints at 22-230 GHz, models with higher Lorentz factor have black hole shadow diameters smaller than observed. Vice versa, we show in Fig. \ref{fig:gamma_ratio} that the fraction of models passing the jet-counterjet ratio increases with increasing bulk Lorentz factors. Small Lorentz factors tend to produce too much counterjet emission, as shown in Fig. \ref{fig:gamma_ratio_fill}. Decreasing $\Gamma_j$ reduces Doppler boosting of the approaching jet while enhancing counterjet emission, quickly driving the simulated ratios outside the observed range. Taking these two competing trends together, we can constrain the bulk Lorentz factor to $\Gamma_j \sim 1.5$.

\medskip
Overall, Fig. \ref{fig:histograms} indicates that the allowed region of parameter space is compact, favoring a moderately spinning black hole system with parabolically collimated, mildly relativistic, hot jets with shallow thermal gradients and small densities.

\subsection{Full multi-parameter sweep} \label{sec:multiparameter_sweep}

While Sect.~\ref{sec:global_parameter_trends} quantified marginal passing fractions for individual parameters, here we answer the question how the observational constraints intersect in the full seven-dimensional parameter space. Figure~\ref{fig:all_params} in Appendix~\ref{app:parameter_sweep} visualizes this structure for a representative spin ($a=0.0$), hierarchically organizing the parameter space into nested two-dimensional slices.

On the lowest level, each small panel displays passing and non-passing combinations in the $(n_{0,j}, \beta_j)$ plane. Passing combinations are shown in black, non-passing combinations remain white. These small panels are grouped into medium-level panels (6x7) that vary the opening angle $\theta_o$ and collimation index $q$, while holding $(T_{0,j}, \Gamma_j)$ fixed. We show two exemplary slices of these medium-level panels in Fig. \ref{fig:4_5_3} and Fig. \ref{fig:4_5_5}. The full grid then varies $(T_{0,j}, \Gamma_j)$ across the top-level structure. This representation makes explicit how successive constraints carve out the viable parameter region.

Figures~\ref{fig:all_params}, \ref{fig:all_params_jet}, and \ref{fig:all_params_all_constraints} show the effect of progressively stronger constraint sets: (i) jet-profile constraints at 22--86\,GHz, (ii) inclusion of 230\,GHz and mm-flux limits, and (iii) the full set including the jet-counterjet ratio and shadow constraints.

The combined observational constraints sharply limit the viable region, reducing the seven-dimensional space to several distinct clusters.

\paragraph{Geometric filtering (jet-profile constraints):}

The 22--86\,GHz transverse-width constraints primarily act on geometric parameters. In Fig.~\ref{fig:all_params}, viable solutions concentrate at larger collimation indices ($q \gtrsim 1.6$), confirming that parabolic geometries naturally reproduce the observed width relation $w \propto z^{0.5-0.6}$. 

Simultaneously, acceptable models cluster at opening angles $44^\circ \lesssim \theta_o \lesssim 48^\circ$. Smaller openings underpredict the transverse width at $z\sim0.2$--$0.4$\,mas, while very large openings overpredict it. Many $(\theta_o,q)$ combinations contain no passing models whatsoever, demonstrating that the jet geometry is already strongly constrained by cm--mm VLBI data alone.

Figure \ref{fig:4_5_3} shows one of the medium-level slices extracted from Fig. \ref{fig:all_params} for $(T_{0,j}, \Gamma_j) = (20,\,1.2)$. This figure visualizes how variations in $(n_{0,j}, \beta_j)$ are filtered by different combinations of $(\theta_o, q)$.

A clear geometric degeneracy emerges: viable $(\theta_o,q)$ pairs trace a diagonal band across the medium-level panels. A wider opening angle can compensate for a smaller collimation index, and vice versa, producing similar transverse widths at $\sim300\,\mu$as from the black hole. This degeneracy reflects the fact that the observed jet profile constrains the effective shape of the sheath rather than uniquely determining its parametric representation.

At this stage, however, the allowed region remains extended in $(n_{0,j},\beta_j,T_{0,j},\Gamma_j)$, indicating that large-scale jet morphology is only weakly sensitive to thermodynamic parameters.

Moreover, we see that for this combination, either all combinations of $\beta_j$ and $n_{0,j}$ are passing, or all are non-passing, indicating a weak dependence when we study a highly relativistic jet. In Fig. \ref{fig:4_5_5}, we show a similar slice for the combination $(T_{0,j}, \Gamma_j) = (20 \times 10^{11}\,\mathrm{K},\,1.2)$. Compared to the $\Gamma_j = 1.2$ case, the number of passing models is reduced: Passing models now require $n_{0,j}$ to be in the upper part of the explored range and $\beta_j$ to be close to zero, underscoring the degeneracy between these two parameters.

Figure \ref{fig:reverted} finally shows a complementary set of slices, now fixing $(n_{0,j},\beta_j) = (0.1,\,0.01)$ and scanning the 2D plane of $(T_{0,j}, \Gamma_j)$ across different $(\theta_o, \mu_q)$. This slice reinforces our findings that the 22-86 GHz jet profile is less sensitive to $\Gamma_j$, and prefers high temperatures. Moreover, this figure shows again the correlation between $\theta_o$ and $q$ discussed above.

\paragraph{Thermodynamic filtering: mm-flux and 230\,GHz constraints:}

Including the 230\,GHz jet limits and total mm-flux constraints (Fig.~\ref{fig:all_params_jet}) introduces a qualitatively different selection effect. These constraints directly couple density and temperature to compact emission near the jet base.

Fig. \ref{fig:all_params_jet} repeats Fig. \ref{fig:all_params}, but includes additionally the 230\,GHz jet constraints. The parameter space of passing models has been reduced significantly. Lower temperatures are almost entirely removed, since cold jets fail to produce sufficient optically thin emission to match the observed large-scale jet brightness without simultaneously violating mm-flux limits. The degeneracy between $n_{0,j}$ and $\beta_j$ becomes significantly reduced: viable models shift toward lower densities. $\Gamma_j$ and $\beta_j$ remain relatively unconstrained.

Importantly, the geometric degeneracy between $(\theta_o,q)$ persists, indicating that mm constraints primarily regulate thermodynamic normalization rather than jet shape.

By comparing different temperatures in Fig. \ref{fig:all_params}, we note a correlation between the temperature and the power law index of the temperature for constraints at 22-86 GHz: Models with higher $T_{0,j}$ tolerate higher densities and lower power law indices $\beta_j$. Colder jets require higher $\beta_j$ to reproduce the large-scale jet profile, thereby violating mm-jet constraints, as visible in Fig. \ref{fig:all_params_jet}. Consequently, viable solutions shift toward hot and moderately dilute jet bases.

\paragraph{Kinematic filtering: jet-counterjet ratio and shadow constraints:}

The final constraint layer (Fig.~\ref{fig:all_params_all_constraints}) dramatically reduces the viable region. The jet-counterjet ratio introduces a strong kinematic selection effect: 

\begin{itemize}
    \item Low Lorentz factors overestimate the jet-counterjet flux ratio.
    \item High Lorentz factors conflict with shadow-diameter and mm-flux constraints.
\end{itemize}

The intersection of these opposing trends confines the viable region to mildly relativistic flows, $\Gamma_j \sim 1.5$. This behavior indicates that the jet base at $\sim 5\,r_g$ cannot already be strongly accelerated, consistent with 86\,GHz VLBI measurements that find only mildly relativistic speeds at $\sim 100\,\mu$as scales.

Simultaneously, steep temperature gradients are disfavored because they enhance outer-jet emission and increase counterjet visibility. Only steeper gradients ($\beta_j \gtrsim 0.1$) remain compatible with all observables.

The jet-counterjet ratio therefore imposes one of the strongest constraints in this study. When applied together with the flux, and width-profile constraints, it restricts the physically plausible model space to a remarkably compact region.

\paragraph{Collapse of the seven-dimensional space:}

\begin{table*}[ht]
\centering
\caption{Explored and favored model parameter ranges}
\label{table:parameter_results}
\begin{tabular}{lccc}
\hline\hline
Parameter & Explored range & Favored range & Mainly constrained by \\
\hline
Black hole spin $a$ 
& $-0.94 \rightarrow 0.94$ 
& $-0.5 \lesssim a \lesssim 0.5$
& shadow diameter + 230 GHz jet constraints \\

Jet collimation index $q$ 
& $[1.0,2.0]$ 
& $q \sim 1.8-2.0$ 
& transverse jet-width profile at 22--86 GHz \\

Opening angle $\theta_o$ 
& $24^\circ-70^\circ$ 
& $44^\circ-48^\circ$ 
& transverse jet widths at 22--86 GHz \\

Jet electron density $n_{0,j}$ 
& $0.001-0.1~\mathrm{cm^{-3}}$ 
& $n_{0,j}\lesssim0.01~\mathrm{cm^{-3}}$ 
& 230 GHz jet-emission limits + total mm flux \\

Jet electron temperature $T_{0,j}$ 
& $(0.1-20)\times10^{11}~\mathrm{K}$ 
& $T_{0,j}\gtrsim 20\times10^{11}~\mathrm{K}$ 
& jet detectability at 22-230 GHz \\

Jet temperature power law index $\beta_j$ 
& $[0.01,0.3]$ 
& $\beta_j\gtrsim 0.1$ 
& jet-profile + jet-counterjet constraints \\

Bulk Lorentz factor $\Gamma_j$ 
& $[1.01,2.0]$ 
& $\Gamma_j\sim1.5$ 
& jet-counterjet ratio + shadow constraints \\
\hline
\end{tabular}
\tablefoot{The final column identifies the dominant observational
constraints on each parameter of the semi-analytic accretion--jet model.}
\end{table*}

Taken together, the full sweep shows that the observational constraints do not merely prefer a broad class of solutions but instead collapse the seven-dimensional parameter space into a compact cluster characterized in Tab. \ref{table:parameter_results}. This region corresponds to a hot, parabolically collimated, mildly relativistic jet sheath emerging from the inner $\sim 5\,r_g$ of the system.

Importantly, the constraints arise from different observables acting on distinct physical aspects of the model: geometry from jet profiles, thermodynamics from mm flux limits, relativistic kinematics from the jet-counterjet ratio, and compact structure from EHT shadow properties. The convergence of all these independent constraints toward a single compact region provides strong evidence that the semi-analytic jet prescription captures the essential physics of the M87 jet base.

\section{Discussion}
\label{sec:discussion}

\subsection{A compact physical picture for the 230\,GHz jet base}

The central outcome of this work is that a broad semi-analytic model family, when confronted with constraints spanning cm–mm VLBI jet morphology, EHT shadow observables, multi-epoch short-baseline upper limits on unresolved jet emission, and the jet–counterjet ratio, collapses to a compact region of parameter space (Sect.~\ref{sec:multiparameter_sweep}). Although the parameters entering our jet prescription are simplified, the intersection of these constraints converges to a coherent physical picture: the 230\,GHz emission from the innermost jet is dominated by a hot, parabolically collimated, mildly relativistic emitting sheath emerging from a base height of $\sim 5\,r_g$.

A key result is that no single observable would yield this conclusion in isolation. Individual constraints admit substantial degeneracies. For example, the 22–86\,GHz width profile permits a geometric degeneracy between opening angle and collimation index, since different parameter combinations can reproduce similar transverse widths at fixed core distance. Similarly, density and temperature are partially degenerate in determining synchrotron emissivity. The strength of the multi-frequency and multi-epoch approach lies in the complementarity of the diagnostics: jet widths primarily constrain geometry and favor parabolic collimation with comparatively large opening angles; mm-flux limits and 230\,GHz short-baseline constraints act as thermodynamic filters, excluding jets that are either too cold to produce detectable extended emission or too dense to remain consistent with intermediate-baseline flux limits; the jet–counterjet ratio provides the strongest kinematic constraint, restricting the bulk flow near the jet base to mildly relativistic values; and horizon-scale shadow observables constrain the compact structure and brightness distribution.

\subsection{Spin sensitivity and why it remains weak}

A noteworthy result is that the marginal dependence on black hole spin remains weak until compact shadow constraints are included (Sect.~\ref{sec:global_parameter_trends}). This is physically expected: on scales $\gtrsim100\,\mu$as the jet morphology is set predominantly by geometry and plasma emissivity, while spin primarily impacts the spacetime near the horizon and hence the detailed compact emission distribution. In our model family, the spin dependence enters mainly through the ray-traced compact structure and its inferred diameter and asymmetry; as a consequence, the spin constraints arise indirectly through a joint selection by shadow observables and the jet constraints rather than through the cm--mm jet profile or the black hole shadow constraints alone. 
In GRMHD simulations, the jet power, geometry, and plasma dynamics depend directly on the black-hole spin. Magnetically arrested accretion flows around black holes with $a\gtrsim0.5$ have been found to reproduce the broadband spectrum and collimation profile of M87 \citep{CruzOsorio2022,Fromm2022}, while the radial and azimuthal dynamics of the near-horizon jet also correlate with spin \citep{Moriyama2024}. Our prescription, by contrast, fixes the jet geometry independently of spin and treats the jet density and temperature normalizations as free parameters. It therefore does not capture these physical dependencies, can produce a luminous jet even for $a=0$, and does not provide a self-consistent test of the Blandford--Znajek mechanism \citep{Blandford1977}. A jet at $a=0$ is nevertheless not excluded on physical grounds. Zero spin removes the Blandford--Znajek contribution, but a magnetized accretion flow can still launch an outflow through the Blandford--Payne mechanism \citep{Blandfordpayne82}, and GRMHD simulations of non-spinning black holes produce weaker but non-vanishing jets \citep{M87p5}. The relative importance of disk-driven launching in radiatively inefficient flows remains uncertain.
The apparent spin preference in our survey should consequently be interpreted with caution. As shown in Figs.~\ref{fig:all_params} and \ref{fig:spins_diameters}, neither the jet observables nor the black-hole shadow observables independently provide a strong spin constraint. A preference emerges only when the two sets of constraints are applied jointly: among the models that reproduce the jet observables, configurations with large $|a|$ tend to produce slightly smaller ring diameters and are therefore rejected more frequently by the shadow-diameter constraint. We regard the resulting disfavoring of large $|a|$ as a model-dependent outcome that may expose the incomplete coupling between the jet and the black-hole spacetime in our prescription, rather than as robust evidence against a rapidly spinning black hole.
This weak spin dependence agrees with the polarimetric GRMHD analysis of \citet{M87p8}, in which the passing models weakly prefer moderate over large spins (their Fig.~12). The jet-power lower limit \citep{M87p5} removes only $a=0$ and does not distinguish moderate from large spins. Both analyses admit $|a|=0.5$.
The favored range, $-0.5\lesssim a\lesssim0.5$, nevertheless includes models with $a=0.5$ that satisfy all constraints and therefore overlaps with the spin range favored by GRMHD modeling of the M87 jet \citep{M87p5,CruzOsorio2022,Fromm2022}.
Spin constraints are likely to tighten as the compact horizon-scale emission becomes robustly separated from surrounding jet emission, particularly through improved coverage probing compact scales, multi-frequency imaging, and polarimetric observables.

\subsection{Relation to 86\,GHz VLBI and the edge-brightened jet}

Our preferred solutions are qualitatively consistent with the emerging picture from 86\,GHz VLBI, which reveals an edge-brightened jet base and suggests that the emission at mm wavelengths is dominated by a sheath-like component rather than a fast spine. In that context, it is natural that our jet prescription favors geometries and thermodynamic profiles that enhance limb-brightened emission while keeping a faint counterjet detectable. The mild bulk Lorentz factors inferred here are also compatible with the notion that the flow has not yet reached its asymptotic velocity regime within a few hundred microarcseconds from the core, and that significant acceleration occurs further downstream.

\subsection{Spectral-index consistency of the preferred models}
\label{sec:spectral_index_consistency}

We do not include the spectral index among our quantitative model-selection criteria. Within the inner $\sim1\,\mathrm{mas}$, the available spatially resolved spectral-index measurements remain affected by limited angular resolution, differences in $(u,v)$ coverage, image registration and core shift, and non-simultaneity. They therefore do not yet provide a sufficiently robust constraint on the scales sampled by our models to warrant rejecting models based on their spectral-index distributions \citep{M87_MWL,Ro2023}.

We nevertheless performed a consistency test to verify that the preferred models remain physically reasonable when the assumed relativistic $\kappa$ electron distribution is varied. We find that this variation does not substantially change the transverse jet-width profile and that the jet retains an optically thin, non-thermal emitting component. A detailed exploration of the dependence on $\kappa$ is deferred to future work.

Qualitatively, the synthetic spectral-index maps show an inverted compact ring region, an approximately flat spectrum at the jet base, and a transition to negative spectral indices farther downstream (Fig.~\ref{fig:raytrace_freq}). This behavior is consistent with the general trend observed in M87: a flat or mildly inverted radio core followed by a progressively steeper, optically thin spectrum with increasing distance along the jet \citep{Hada2012,M87_MWL,Ro2023}. On event-horizon scales, \citet{Zhao2026} derived the first spatially resolved spectral-index map of M87* from nearly simultaneous 86 and 230\,GHz images obtained in 2018, and found a transition from positive to negative spectral indices close to the radius of the 86\,GHz ring, consistent with frequency-dependent synchrotron opacity in the innermost accretion flow. Our synthetic maps show the same qualitative transition from an inverted compact region to optically thin emission (Fig.~\ref{fig:raytrace_freq}). Since the downstream steepening has primarily been measured on scales larger than the inner milliarcsecond considered here, we interpret this agreement as a physical cross-check rather than an additional fitting constraint.

\subsection{Model limitations and interpretation caveats}

Several simplifications in our semi-analytic prescription should be kept in mind when interpreting the inferred parameter ranges.

First, the jet kinematics are described by a constant bulk Lorentz factor and do not include an explicit acceleration zone. Real jets are expected to accelerate and collimate gradually, which may alter the mapping between counterjet visibility and intrinsic flow speed. The flow also carries no intrinsic rotation, which would mainly introduce a brightness asymmetry between the two limbs that we do not use as a constraint. We defer this additional constraint and parameter to future work when more constraining data on the brightness asymmetry of the limbs may be available. Second, we adopt stationary and axisymmetric plasma distributions and therefore do not capture time variability, turbulence, or non-axisymmetric structures that could influence the apparent brightness distribution and asymmetry. Third, we assume a purely toroidal magnetic field and fix the electron distribution in both the disk and jet to a relativistic $\kappa$ distribution with $\kappa=3.5$. Alternative magnetic-field geometries, values of $\kappa$, or spatially varying particle-heating prescriptions could modify the detailed spectral behavior and brightness distribution, and may shift the favored thermodynamic parameters. A systematic exploration of these effects is deferred to future work.

We fixed the inclination at $i=163^\circ$ \citep{Mertens2016,Walker2018,M87p1}. The inclination is among the most tightly constrained observables of M87, with reported uncertainties of only approximately $2^\circ$--$3^\circ$ \citep{Mertens2016}. To illustrate its effect conservatively, Fig.~\ref{fig:inclination_comparison} in Appendix~\ref{app:inclination_kappa} compares otherwise identical models at $i=153^\circ$, $163^\circ$, and $173^\circ$, thereby covering a range considerably wider than the observational uncertainty. The comparison shows that inclination primarily changes the projected opening angle and extent of the jet.

Its influence on the inferred parameters can be understood analytically. Projection rescales the core distance by $\sin i$ but leaves the transverse jet width unchanged, so that the power-law index of the width profile, and with it the preference for parabolic collimation, does not depend on inclination. The width at a fixed projected distance changes, and this change is absorbed by the opening angle through Eq.~\eqref{eqn:jet_parametetric}. A different inclination would therefore shift the favored range of $\theta_o$ and extend the $(\theta_o,q)$ degeneracy discussed in Sect.~\ref{sec:multiparameter_sweep}. The jet--counterjet ratio is governed mainly by the line-of-sight component of the bulk velocity, so changing the inclination would require a compensating change in $\Gamma_j$, shifting its inferred value within the mildly relativistic regime.

Finally, the constraints derived from different epochs implicitly assume that certain properties of the inner jet remain approximately stable over several years. While the shadow morphology appears relatively stable, the jet is known to vary at larger scales, and variability at $\lesssim200\,\mu$as scales cannot yet be ruled out. In that sense, the parameter region identified here should be interpreted as the set of time-averaged or typical conditions consistent with the ensemble of current measurements.

\subsection{Observational tests and predictions}

Despite these caveats, the compact allowed parameter region yields several testable predictions.

(i) Improved short-baseline coverage at 230\,GHz should either detect extended emission at the level implied by the surviving sheath solutions and transform upper limits into tight constraints, which would directly constrain the remaining density--temperature degeneracy.

(ii) Multi-frequency (86/230/345\,GHz) morphology should provide a strong discriminant between hot-sheath emission and more compact, strongly beamed jet-base scenarios. In particular, if the 230\,GHz emission is sheath-dominated, the apparent jet opening and limb brightening should evolve smoothly with frequency rather than exhibiting abrupt compactification.

{(iii) Polarimetric constraints are likely to be decisive, since the magnetic field geometry enters the polarized emission directly. For optically thin synchrotron emission the electric vector is perpendicular to the projected field, so a purely toroidal field produces electric vectors predominantly aligned with the jet axis and a polarization profile symmetric about it. A poloidal component rotates the electric vectors and makes the transverse polarization profile asymmetric, and Faraday rotation within the sheath adds a further dependence on the field direction. Helical fields have been suggested for the M87 jet from VLBI polarimetry \citep{Nikonov2023}, and near the horizon EHT polarimetry favors magnetically arrested flows with dynamically important fields \citep{M87p8}. Polarimetric modeling would therefore break degeneracies that total intensity leaves open.}

These measurements will enable tighter constraints on the jet acceleration region, plasma composition, and the physical link between the shadow emission and the emerging jet. We leave an extension of the analysis presented in this manuscript to the polarimetric domain to subsequent work.

\section{Conclusion}
\label{sec:conclusion}

We have investigated the connection between the M87* black hole shadow and the innermost $\sim1000\,\mu$as of the jet by confronting a semi-analytic accretion--jet model with a broad set of radio constraints spanning 22--230\,GHz. The constraints include (i) transverse jet width and profile measurements at 22--86\,GHz, (ii) conservative multi-epoch upper limits on unresolved jet emission on intermediate EHT baselines at 230\,GHz, (iii) EHT shadow observables (ring diameter, flux, and asymmetry), and (iv) the jet--counterjet ratio inferred from cm--mm VLBI.

Our main results are:

\begin{enumerate}
    \item The 22--86\,GHz jet-profile constraints strongly favor parabolic collimation and bracket the opening angle, indicating that the innermost jet geometry is already tightly constrained by existing VLBI width measurements.
    \item The 230\,GHz and mm-flux constraints exclude cold or overly dense jets that would either underproduce detectable extended emission or overproduce flux on intermediate EHT baselines across multiple epochs.
    \item The jet-counterjet ratio provides the strongest kinematic constraint, restricting the bulk motion near the jet base to mildly relativistic values and disfavoring both very slow flows (excessive counterjet emission) and strongly relativistic flows (in tension with compact-structure and mm-flux constraints).
    \item The intersection of all constraints collapses the explored parameter space to a compact cluster corresponding to a hot, parabolically collimated, mildly relativistic emitting jet sheath characterized by $-0.5 \lesssim a \lesssim 0.5, q \approx 1.8, 44^\circ \lesssim \theta_o \lesssim 48^\circ, T_{0,j} \gtrsim 20, \Gamma_j \approx 1.5, \beta_j \gtrsim 0.1, n_{0,j} \lesssim 0.01.$
\end{enumerate}

While the semi-analytic nature of the model entails important simplifications (in particular the absence of an explicit acceleration region, axisymmetry, and the adoption of a fixed relativistic $\kappa$ electron distribution) the fact that independent observables converge toward a single compact region suggests that the dominant ingredients of the M87 jet base are already accessible with current multi-frequency VLBI data.

We emphasize that this work represents a first step in a hierarchical exploration of the M87 accretion--jet system and that its conclusions are derived within a deliberately simplified semi-analytic framework designed to enable a controlled and computationally feasible exploration of parameter space. We restrict the model to seven free parameters and assume a stationary and axisymmetric accretion--jet configuration in Kerr spacetime, thereby neglecting time variability, turbulence, and non-axisymmetric structures expected in realistic GRMHD flows. The jet is represented by a geometrically prescribed, collimated emitting sheath with a constant bulk Lorentz factor and purely poloidal motion, omitting internal acceleration, jet rotation, and dynamical feedback between the jet and accretion flow. Its density and temperature follow parametric power-law prescriptions, the magnetic field is assumed to be purely toroidal rather than helical, and the electron distribution is fixed to a relativistic \(\kappa\)-distribution without exploring alternative particle-acceleration scenarios. Moreover, the jet density and temperature normalizations are independent of the black-hole spin, so the model does not couple the jet power self-consistently to the available rotational energy and does not test the Blandford--Znajek mechanism. The analysis combines constraints from multiple observing epochs under the assumption of an underlying quasi-steady configuration and does not yet incorporate observables requiring additional physical complexity, including polarization, limb-brightness asymmetry, the compact 86\,GHz ring-like structure, and time-resolved morphology. Extending the model to include these effects, exploring the resulting higher-dimensional parameter space, and comparing it with the full set of available observables would exceed the scope and computational resources of the present study. Although these assumptions limit our ability to describe transient and small-scale processes, they allow us to isolate the dominant dependencies between observables and physical parameters. Our results should therefore be interpreted primarily as a down-selection of parameter space: we identify configurations that can already be excluded and establish which observables are responsible for rejecting them, rather than claiming a unique or fully self-consistent physical solution. The small number of parameter combinations satisfying all constraints may partly reflect the limited flexibility of the model itself. Subsequent work will extend the analysis to time-dependent, compact multi-frequency, and polarimetric observables, using the parameter space identified here as a starting point rather than repeating an unconstrained search over the full grid.

\begin{acknowledgements}
Saurabh and H. M\"uller have contributed equally to this work. H. M\"uller acknowledges financial support through the Jansky fellowship program of the National Radio Astronomy Observatory. We thank Frederic Vincent for insightful discussions and assistance with the modeling. The National Radio Astronomy Observatory is a facility of the National Science Foundation operated by Associated Universities, Inc. 
This research was supported through a PhD grant from the International Max Planck Research School (IMPRS) for Astronomy and Astrophysics at the Universities of Bonn and Cologne. 
This work is part of the M2FINDERS project which has received funding from the European Research Council (ERC) under the European Union’s Horizon 2020 Research and Innovation Program (grant agreement No 101018682). MW is supported by a Ramón y Cajal grant RYC2023-042988-I from the Spanish Ministry of Science and Innovation and acknowledges financial support from the Severo Ochoa grant CEX2021-001131-S funded by MCIN/AEI/ 10.13039/501100011033.

\end{acknowledgements}

\bibliography{references}
\bibliographystyle{aa}

\clearpage
\begin{appendix}
\onecolumn

\section{Effect of inclination and $\kappa$}
\label{app:inclination_kappa}

\begin{figure}[H]
    \centering
    \includegraphics[
        width=\textwidth,
        height=0.34\textheight,
        keepaspectratio
    ]{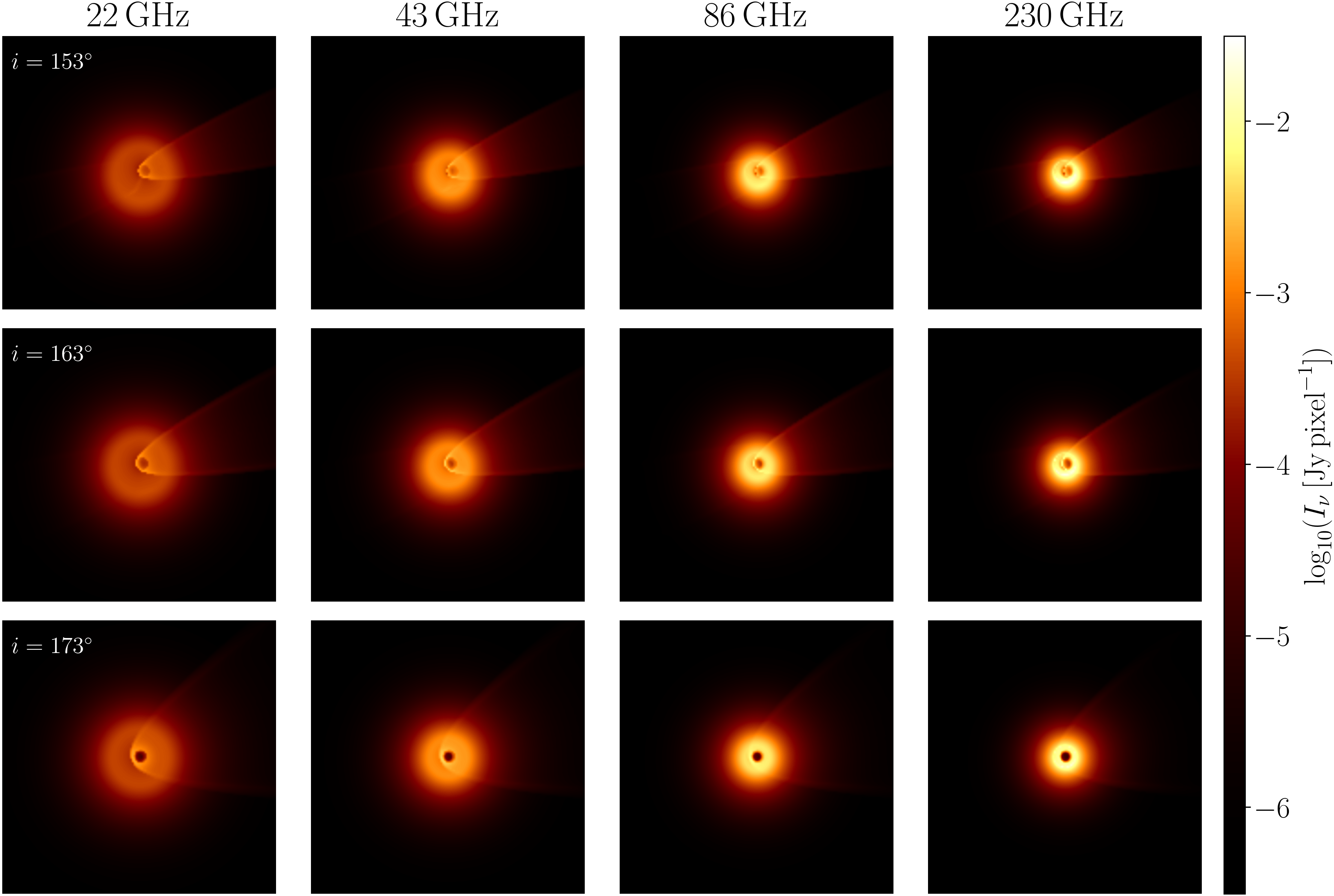}
    \caption{Synthetic total-intensity images at 22, 43, 86, and
    230 GHz for $i=153^\circ$, $163^\circ$, and $173^\circ$.
    All other parameters are fixed, and all panels share the same
    logarithmic intensity scale.}
    \label{fig:inclination_comparison}
\end{figure}

\vspace{-0.7em}

\begin{figure}[H]
    \centering
    \includegraphics[
        width=\textwidth,
        height=0.34\textheight,
        keepaspectratio
    ]{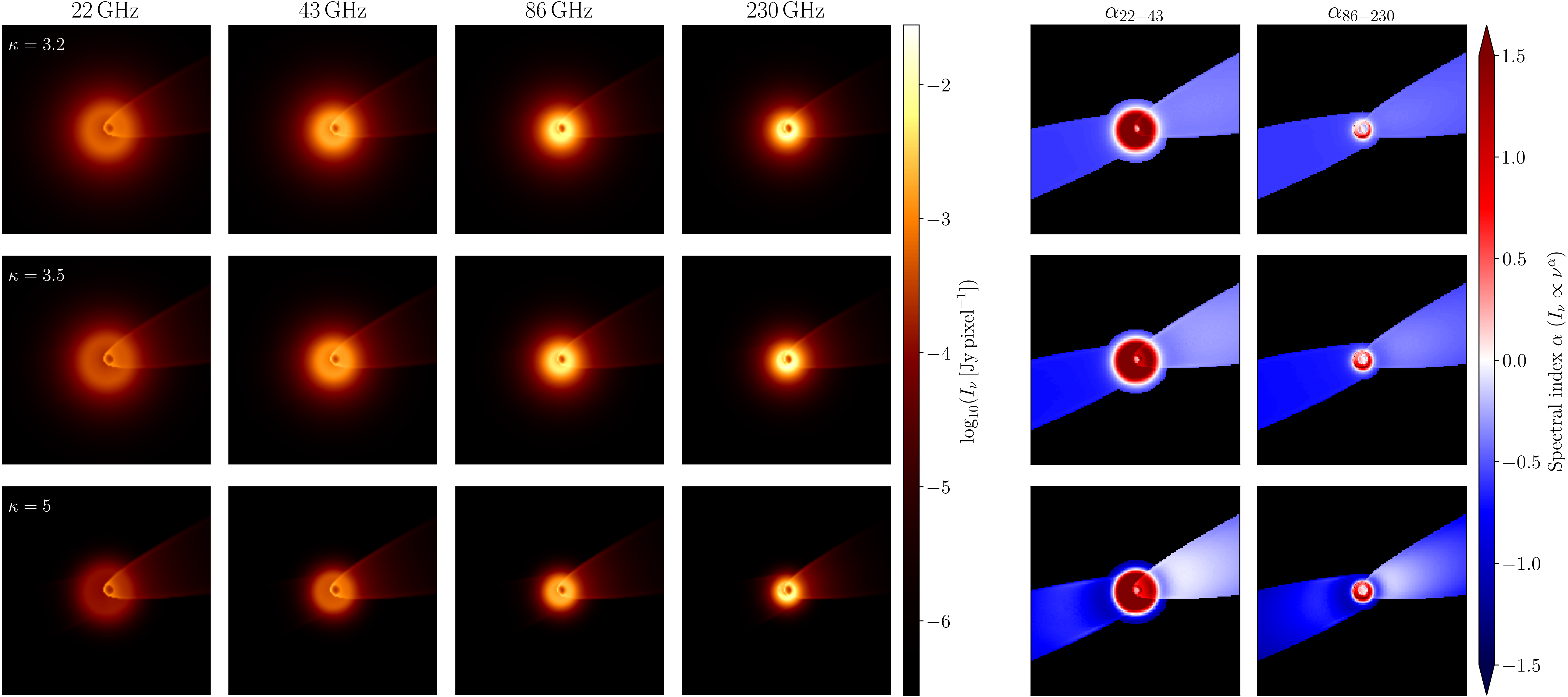}
    \caption{Synthetic total-intensity images at 22, 43, 86, and
    230 GHz for $\kappa=3.2$, $3.5$, and $5.0$. All other parameters
    are fixed, and all panels share the same logarithmic intensity
    scale.}
    \label{fig:kappa_comparison}
\end{figure}

\clearpage
\section{Multi-parameter sweep figures}
\label{app:parameter_sweep}

\begin{figure}[H]
    \centering
    \includegraphics[width=\linewidth,height=0.78\textheight,keepaspectratio]{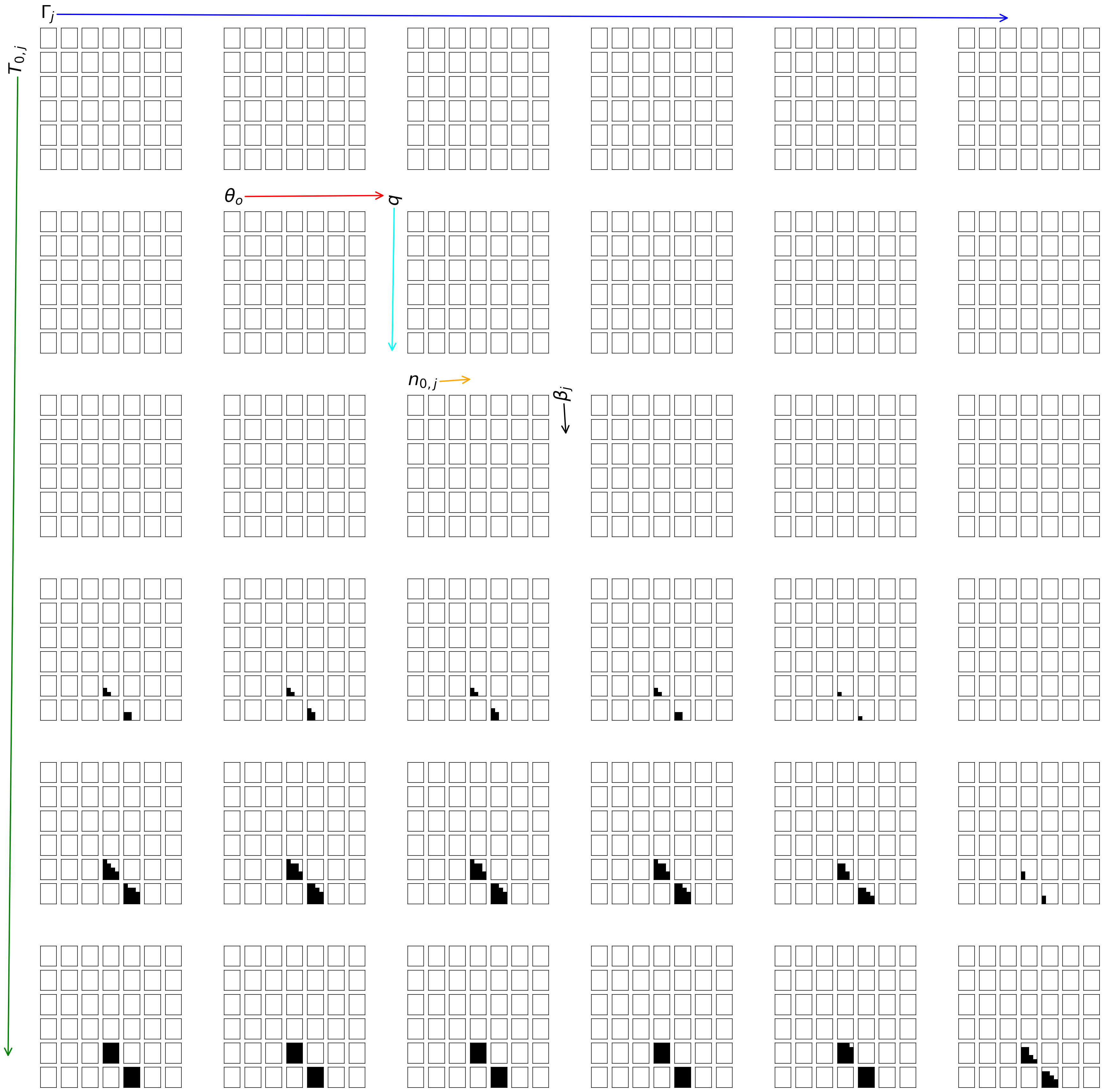}
    \caption{Composite figure of models that pass all 22-86 GHz jet constraints (except for the jet-counterjet ratio) for a fixed spin $a=0.0$. The figure shows slices through a seven-dimensional data cube on three levels. On the lowest level, the small panels show the passing/non-passing for varying density $n_{0,j}$ and $\beta_j$, while $\Gamma_j$, $T_{0,j}$, $\theta_o$ and $q$ remain fixed. Passing models are indicated by a black cell and non-passing models by a white cell. We arrange these panels of passing and non-passing models in 6x7 medium level panels, changing the opening angle $\theta_o$ and $q$, while holding $\Gamma_j$ and $T_{0,j}$. On the top level, we arrange these medium level panels on 6x6 grid changing the temperature as well as $\Gamma_j$. In this way, the figure combines the passing and non-passing of all models (for a fixed spin) that we tested in this work.}
    \label{fig:all_params}
\end{figure}

\begin{figure}[!htp]
    \centering
    \includegraphics[width=\linewidth]{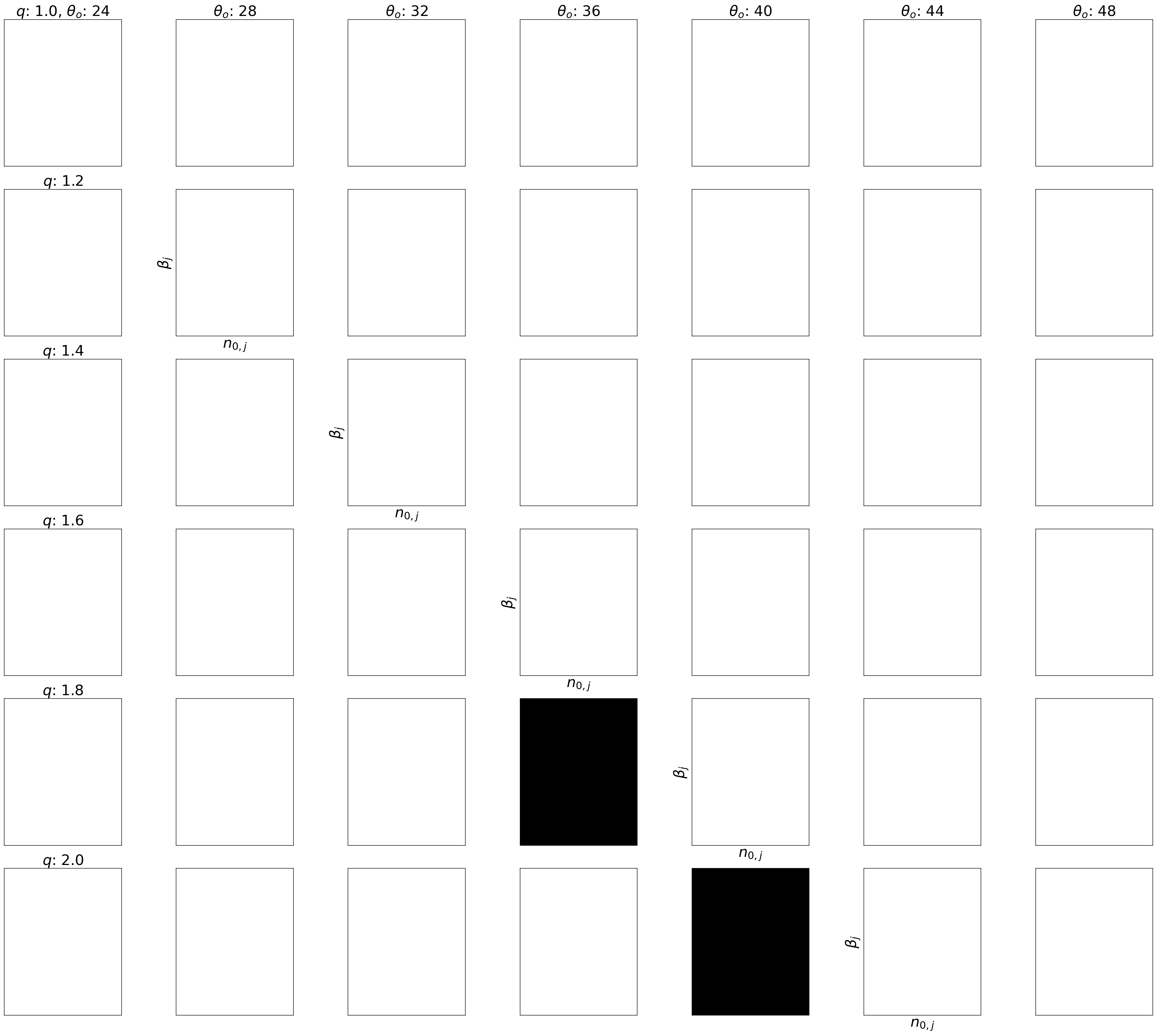}
    \caption{Slice through the table presented in Fig. \ref{fig:all_params} with $a=0.0$, $T_{0,j} = 20 \times 10^{11}\,\mathrm{K}$, $\Gamma_j = 1.2$ (one medium level panel).}
    \label{fig:4_5_3}
\end{figure}

\begin{figure}[!htp]
    \centering
    \includegraphics[width=\linewidth]{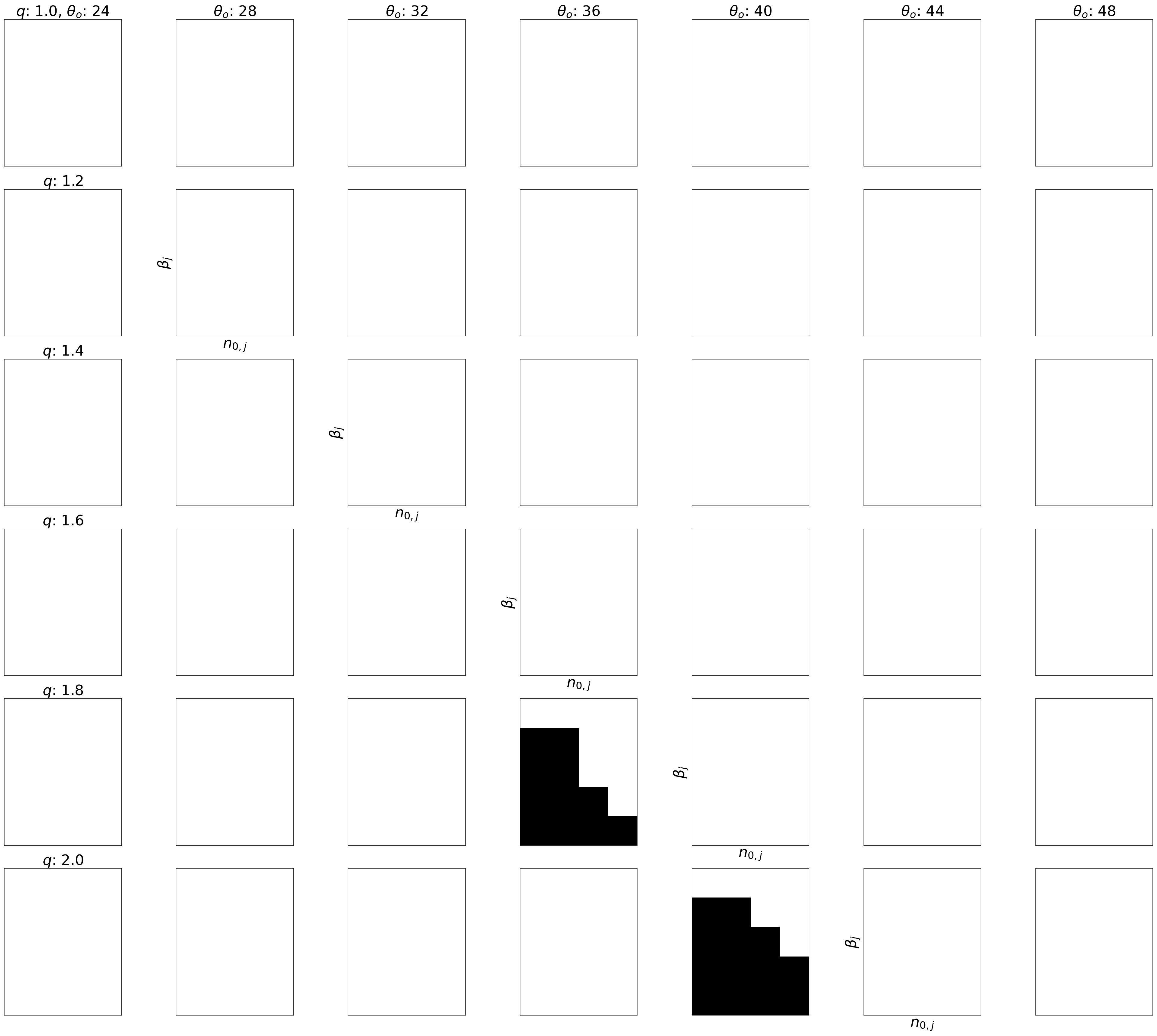}
    \caption{Slice through the table presented in Fig. \ref{fig:all_params} with $a=0.0$, $T_{0,j} = 20 \times 10^{11}\,\mathrm{K}$, $\Gamma_j = 2.0$ (one medium level panel)}
    \label{fig:4_5_5}
\end{figure}

\begin{figure}[!htp]
    \centering
    \includegraphics[width=\linewidth]{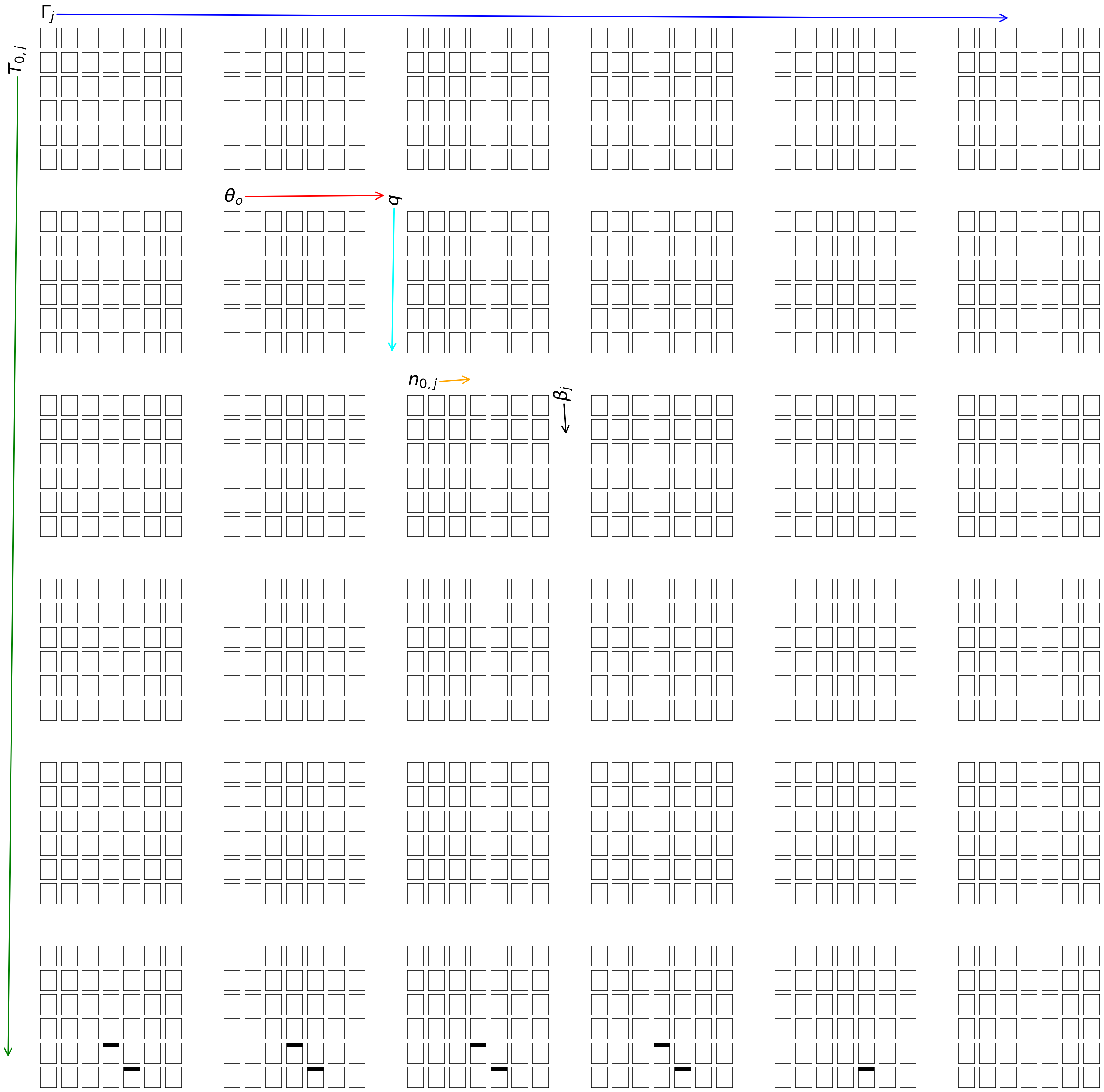}
    \caption{Same as Fig. \ref{fig:all_params}, but also including the 230 GHz constraints (jet and black hole shadow).}
    \label{fig:all_params_jet}
\end{figure}

\begin{figure}[!htp]
    \centering
    \includegraphics[width=\linewidth]{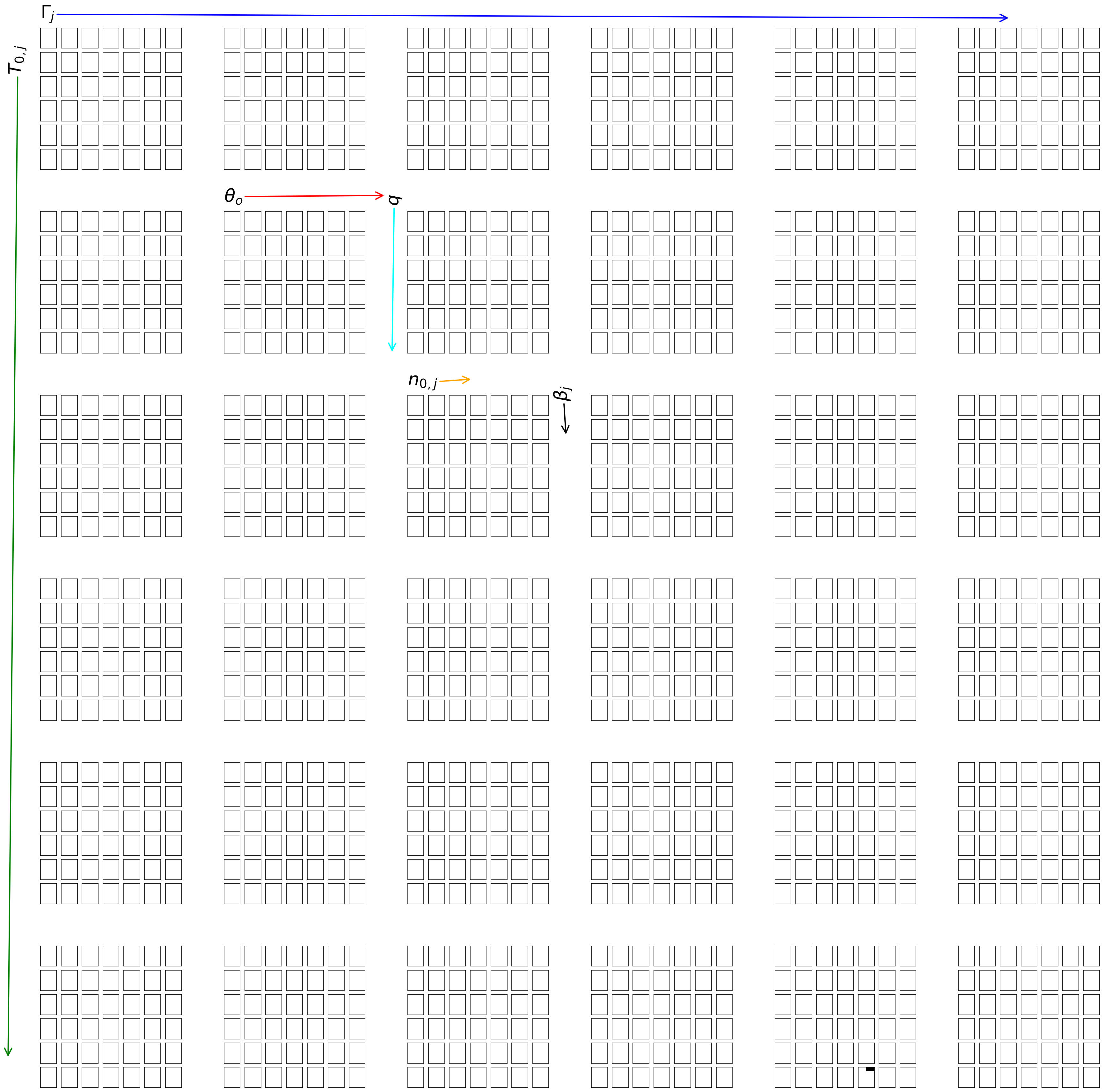}
    \caption{Same as Fig. \ref{fig:all_params}, but also including the jet-to-counter-jet constraint.}
    \label{fig:all_params_all_constraints}
\end{figure}

\begin{figure}[!htp]
    \centering
    \includegraphics[width=\linewidth]{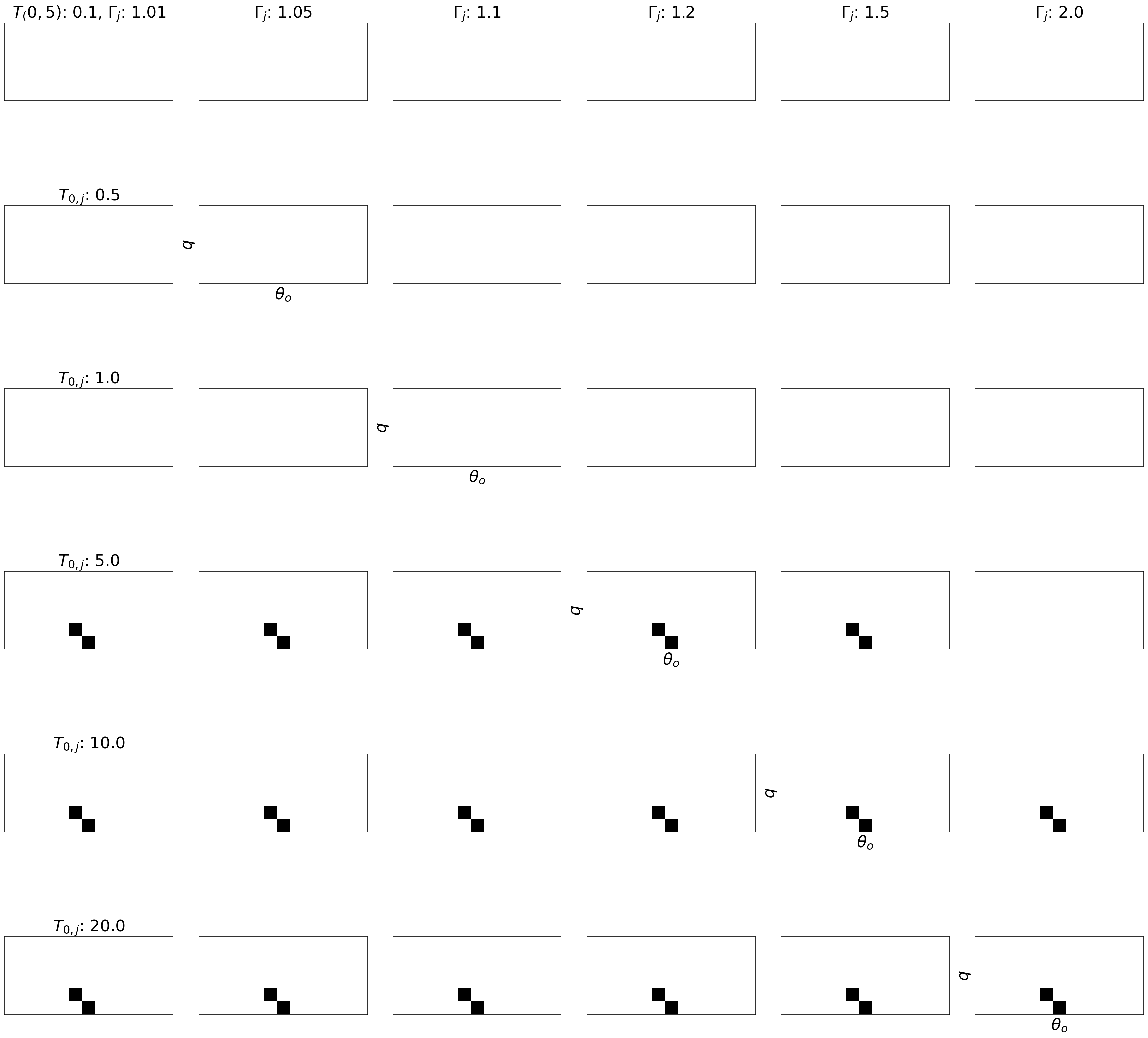}
    \caption{Slice through the table presented in Fig. \ref{fig:all_params} with $a=0.0$, $n_{0,j} = 0.1\,\mathrm{cm}^{-3}$, $\beta_{0,j} = 0.01$ (one medium level panel)}
    \label{fig:reverted}
\end{figure}

\clearpage
\end{appendix}

\end{document}